\documentclass[aps,prd,twocolumn,superscriptaddress,longbibliography,nofootinbib,10pt]{revtex4-2}
\usepackage{graphicx}
\usepackage[hidelinks]{hyperref}
\usepackage{amsmath}
\usepackage{amssymb}
\usepackage[dvipsnames]{xcolor}
\usepackage{orcidlink}
\usepackage{xspace}

\graphicspath{{figures/}}
\usepackage{comment}
\usepackage[normalem]{ulem}

\begin{document}

\title{Oscillon Decay via Kinetic Coupling after E-model $\alpha$-attractor Inflation}

\author{Islam Khan\,\orcidlink{0000-0001-8836-3604}}
\email{rrb8bs@uvawise.edu}
\affiliation{Department of Natural Sciences, University of Virginia's College at Wise, Wise, Virginia, 24293, U.S.A.}
\author{John T. Giblin, Jr.\,\orcidlink{0000-0003-1505-8670}}
\email{giblinj@kenyon.edu}
\affiliation{Department of Physics, Kenyon College, Gambier, Ohio 43022, U.S.A.}
\affiliation{CERCA/ISO, Department of Physics, Case Western Reserve University, Cleveland, Ohio 44106, U.S.A.}
\affiliation{Center for Cosmology and AstroParticle Physics (CCAPP) and Department of Physics, The Ohio State University, Columbus, Ohio 43210, U.S.A.}

\begin{abstract}
We study post-inflationary oscillon dynamics in an E-model $\alpha$-attractor scenario in which the inflaton is kinetically coupled to an ultralight axion. We perform nonlinear three-dimensional lattice simulations using {\tt GABE} to investigate how this interaction affects both the formation of oscillons and their subsequent evolution. We find that oscillons can still form in the presence of kinetic coupling for $\mu_V \lesssim 0.08\,M_{\mathrm{Pl}}$. However, within the parameter regime that can be reliably evolved, fully formed oscillons undergo decay or become destabilized at later times for $\mu_W \gtrsim 0.06\,M_{\mathrm{Pl}}$ due to the kinetic interaction. The fraction of the total inflaton energy contained in regions identified as oscillons reaches a maximum of $40$--$50\%$ before declining to approximately $10\%$. Although our results do not provide direct evidence that oscillons decay into the $\chi$ sector, they show that kinetic coupling can induce decay or destabilize otherwise stable, long-lived oscillons, thereby modifying the post-inflationary dynamics of the E-model $\alpha$-attractor. This points to a novel mechanism through which kinetic interactions can influence oscillon lifetimes.
\end{abstract}

\maketitle

\section{Introduction} \label{sec:Intro}

The inflationary scenario {\cite{PhysRevD.23.347, Linde:1981mu, Linde:1982zj, Albrecht:1982wi, Linde:1983gd}} describes an epoch in the early Universe when the observable Universe expands almost exponentially. It provides a compelling solution to several puzzles of the hot Big Bang cosmology, including the horizon and flatness problems, while simultaneously offering a mechanism for the origin of the observed large-scale structure through the generation of primordial density perturbations \cite{Tegmark_2004, Seljak_2005, Blake_2011}. In the simplest scenario, inflation is driven by a single canonical scalar field, the \textit{inflaton}, evolving in a slow-roll regime whose potential energy dominates the energy budget of the Universe. Generally, after inflation ends, the inflaton undergoes coherent oscillations about the minimum of its potential. The energy contained in the inflaton field must then transfer to other degrees of freedom and, inevitably, produce a hot thermal state during a phase known as \textit{reheating}, thereby repopulating the Universe with relativistic particles and setting the stage for radiation domination. Despite its central role in connecting inflation to the hot Big Bang cosmology, reheating remains one of the least understood stages in the thermal history of the Universe.

Early studies treated reheating as a perturbative decay process of the inflaton \cite{PhysRevLett.48.1437, 1982PhLB..116..329D, 1982PhLB..117...29A}. However, it is now well established that the initial stage of reheating, commonly referred to as \textit{preheating}, can proceed through highly nonperturbative and explosive dynamics \cite{Traschen:1990sw, Kofman_1994,Shtanov_1995, Kofman:1997yn} (for a review, see Ref.~\cite{Amin:2014eta}). These include parametric resonance of fields coupled to the inflaton, self-resonance of the inflaton fluctuations \cite{Lozanov:2017hjm}, and tachyonic instabilities in models with spontaneous symmetry breaking \cite{Felder:2000hj, PhysRevD.64.123517}. Such processes can lead to rapid and efficient energy transfer and strong nonlinear dynamics. In models--particularly those in which the near-equilibrium potential has a slightly negative self-interaction \cite{Amin:2010xe,Amin:2011hj,Lozanov:2017hjm}--these nonlinear effects can also give rise to spatially localized field configurations known as \textit{oscillons} \cite{Bogolyubsky:1976nx, Bogolyubsky:1976sc, Gleiser:1993pt, Copeland:1995fq, Kasuya:2002zs, Saffin:2006yk, Hertzberg:2010yz, Amin:2011hj, Salmi:2012ta, Antusch_2018, Ibe:2019vyo, Gleiser:2019rvw, Antusch:2019qrr, Zhang:2020bec, vanDissel:2023zva}.

The cosmological consequences of such configurations are significant. Long-lived oscillons behave effectively as nonrelativistic matter, corresponding to an equation of state $w \simeq 0$ \cite{Amin:2011hj, Lozanov:2017hjm}. If the Universe enters an oscillon-dominated phase, oscillons can contain a significant fraction of its energy density and delay the onset of radiation domination \cite{Lozanov:2016hid, Lozanov:2017hjm}, making the eventual decay of oscillons into relativistic degrees of freedom a necessary part of the post-inflationary evolution. Oscillons also gradually lose energy through scalar-wave emission; however, this process alone can be too slow to efficiently end an oscillon-dominated phase~\cite{Fodor:2009kf, Hertzberg:2010yz, Zhang:2020bec, Olle:2019kbo}. 

A natural question, therefore, is what dynamical mechanisms can drive oscillon decay during reheating. One possibility is the interaction of the inflaton with additional fields. Such interactions can suppress oscillon formation \cite{Antusch:2015ziz, Shafi:2024jig} or modify the stability and lifetimes of fully formed oscillons \cite{Cyncynates:2021rtf, Cyncynates:2022wlq}. However, these effects have not yet been explored extensively, largely because resolving these dynamics requires computationally demanding nonlinear lattice simulations.

In Ref.~\cite{Shafi:2024jig}, oscillon decay was studied by coupling the inflaton to a light scalar field through a four-leg interaction in E- and T-model $\alpha$-attractors. This scenario was later investigated in Ref.~\cite{Li:2025ioq}, while Ref.~\cite{Li:2025xtf} also considered a three-point interaction of the form $\phi\chi^2$. In our previous work \cite{Gardner:2026foj}, however, we show that because oscillons maintain a fixed physical size, their comoving sizes shrink as the Universe expands, eventually becoming insufficiently resolved on the comoving lattice. This loss of spatial resolution can result in an apparent decrease in the fraction of energy contained in oscillons, which may be misinterpreted as physical oscillon decay. Although oscillon formation is robust across the resolutions examined, their subsequent decay does not converge. A systematic study of coupling-induced oscillon decay, and more broadly the identification of a robust dynamical decay mechanism, therefore remains technically challenging.

One particularly interesting possibility arises in multifield realizations of $\alpha$-attractor models, where the curved scalar-field manifold gives rise to field-dependent kinetic couplings between the inflaton and additional scalar fields~\cite{Kallosh:2013maa,Kallosh:2013yoa,Kallosh:2014rga}. Preheating in these models can be highly efficient, particularly for strongly curved field spaces, where fluctuations of the additional field can undergo rapid tachyonic amplification~\cite{Krajewski:2018moi,Iarygina_2019,Iarygina:2020dwe}. The resulting nonlinear dynamics can also source stochastic gravitational wave backgrounds~\cite{Krajewski:2022ezo,Adshead:2024ykw}.

Multifield $\alpha$-attractor constructions can naturally contain a light axion kinetically coupled to the dilaton or inflaton through the hyperbolic field-space geometry~\cite{Achucarro:2017ing,Linde:2018hmx,Kallosh:2022vha}. Recently, preheating through this kinetic interaction, or \textit{kinetic preheating}, was studied in an E-model \(\alpha\)-attractor with an ultralight axion~\cite{Adshead:2023nhk, Adshead:2024ykw}, showing that the kinetic interaction can drive extremely efficient preheating without relying on conventional parametric resonance channels. In that construction, a single scale, $\mu$, controls both the inflaton potential and the kinetic coupling, and the resulting tachyonic amplification can make preheating extremely efficient for $\mu\lesssim0.08\,M_{\mathrm{Pl}}$. Oscillons have also been shown to form in a similar region of E-model parameter space in the absence of kinetic coupling~\cite{Lozanov:2017hjm, Mahbub:2023faw,Aurrekoetxea:2023jwd,Shafi:2024jig}, raising the possibility that efficient kinetic preheating may suppress their formation. 

In the present work, we generalize this framework by introducing two independent parameters, $\mu_V$ and $\mu_W$, which separately govern the inflaton potential and the kinetic coupling, respectively. We then show that, within this setup, a kinetic coupling between the inflaton and an ultralight axion can induce the decay of fully formed oscillons or destabilize them on timescales accessible to current lattice simulations. Our results therefore identify a qualitatively new mechanism through which interactions with additional fields can affect oscillon stability and, consequently, their lifetimes during reheating.

The remainder of this paper is organized as follows. In Sec.~\ref{sec:model}, we introduce the two-field model and the independent scales governing the inflaton potential and the dilatonic kinetic coupling. Section~\ref{sec:method} describes the lattice implementation and initial conditions. In Sec.~\ref{sec:results}, we present several numerical diagnostics used to characterize the observed oscillon decay, including the field variances, the energy fraction contained in high energy density regions, energy transfer to the axion field, the gradient energies, and the evolution of the equation of state. We also perform resolution independence tests to check the numerical robustness of our results. Finally, we summarize our results, discuss their interpretation and limitations, and outline directions for future work in Sec.~\ref{sec:summary}.

We work in natural units, setting $\hbar = c = 1$, and define the reduced Planck mass as $M_{\rm Pl} = 1/\sqrt{8\pi G}$.  We adopt the mostly-plus metric signature $(-,+,+,+)$ and assume a rigid, self-consistently expanding, homogeneous and isotropic Friedmann--Lema\^{\i}tre--Robertson--Walker (FLRW) background.

\section{Model} \label{sec:model}

We consider a theory in which the inflaton, $\phi$, is kinetically coupled to an ultralight axion field $\chi$. Both fields are minimally coupled to Einstein gravity, and the system is described by the Lagrangian
\begin{equation} \label{eq:lagrangian}
    \mathcal{L} = -\frac{M_{\mathrm{Pl}}^2}{2} R - \frac{1}{2} (\partial \phi)^2 - \frac{W(\phi)}{2} (\partial \chi)^2 - V(\phi) \, ,
\end{equation}
where $R$ is the Ricci scalar. We consider the asymmetric E-model $\alpha$-attractor potential
\begin{equation} \label{eq:potential}
V(\phi) = \frac{m^2 \mu_V^2}{2}\left(1 - e^{-\phi/\mu_V}\right)^2 ,
\end{equation}
where $\mu_V$ is a free parameter that sets the characteristic scale of the potential. Because the potential is independent of $\chi$, the axion has no bare potential mass. The overall normalization, determined by the parameter $m$, is fixed by matching the amplitude of the scalar power spectrum to the value measured by \textit{Planck} \cite{Planck:2018jri}
\begin{equation}
A_s=\frac{H_{50}^2}{8\pi^2 M_{\rm Pl}^2\epsilon_{50}}=2.1\times10^{-9},
\label{eq:amplitude}
\end{equation}
where $H_{50}$ and $\epsilon_{50}$ denote the Hubble rate and the slow-roll parameter, respectively, evaluated 50 $e$-folds before the end of inflation. Throughout this work, unless otherwise noted, we fix $\mu_V=0.021\,M_{\rm Pl}$, which lies within the regime in which oscillons form after inflation. For this choice, the scalar-spectrum normalization gives $m=1.4620\times10^{-5}\,M_{\rm Pl}$.
In these models, the tensor-to-scalar ratio
\begin{equation}
r \simeq \frac{8}{N_*^2}
\left(\frac{\mu_V}{M_{\mathrm{Pl}}}\right)^2,
\label{eq:tensortoscalar}
\end{equation} 
depends directly on $\mu_V$, while the scalar spectral index,
\begin{equation}
n_s \simeq 1-\frac{2}{N_*},
\label{eq:tilt}
\end{equation}
is approximately independent of $\mu_V$ at leading order~\cite{Achucarro:2017ing}. In Eqs.~(\ref{eq:tensortoscalar}) and (\ref{eq:tilt}), $N_*$ is the number of $e$-folds between horizon exit of the pivot scale and the end of inflation, which we took to be $N_*=50$ in Eq.~(\ref{eq:amplitude}). 

The interaction between $\phi$ and $\chi$ arises from the noncanonical kinetic term of $\chi$, which is controlled by a field-dependent function $W(\phi)$. Such couplings arise in multifield dilaton-axion $\alpha$-attractor models, where the two fields span a hyperbolic field space manifold~\cite{Achucarro:2017ing,Linde:2018hmx,Kallosh:2022vha}. In Refs.~\cite{Adshead:2023nhk, Adshead:2024ykw}, the inflaton potential and kinetic coupling are parametrized by the same scale $\mu$. In contrast, we treat the two scales independently and take
\begin{equation}
\label{eq:dilatoncoupling}
W(\phi)=e^{2\phi/\mu_W},
\end{equation}
where $\mu_W$ sets the curvature scale of the associated two-dimensional hyperbolic field space and controls the strength of the kinetic coupling. Smaller values of $\mu_W$ correspond to more strongly curved field spaces and a more rapidly varying kinetic coupling.

We treat $\mu_W$ and $\mu_V$ as independent parameters governing the kinetic coupling and inflaton potential, respectively, in order to study a regime in which oscillons can first fully form and subsequently decay or otherwise lose stability. When the two parameters are set equal, we find that either the coupling is strong enough to prevent oscillon formation or too weak to significantly affect the oscillons after they form.

\section{Simulation} \label{sec:method}

\subsection{Numerical Implementation} 

We evolve the two-field system defined in Sec.~II using a modified version of {\tt GABE} \cite{Child:2013ria}, a publicly available three-dimensional discretized lattice software designed for nonlinear lattice simulations of scalar field dynamics in an expanding Friedmann–Lema\^{\i}tre–Robertson–Walker (FLRW) background. 

The action in Eq.~\eqref{eq:lagrangian} leads to the classical equations of motion for the inflaton,
\begin{equation}
\label{eq:phieom}
\ddot{\phi} = -3H\dot{\phi} + \frac{\nabla^2 \phi}{a^2} - \frac{\partial V}{\partial \phi} + \frac{e^{2\phi/\mu_W}}{\mu_W} \left(\dot{\chi}^2 - \frac{(\nabla \chi)^2}{a^2}\right),
\end{equation}
and the axion,
\begin{equation}
\label{eq:chieom}
\ddot{\chi} = -3H\dot{\chi} + \frac{\nabla^2 \chi}{a^2} - \frac{2}{\mu_W} \left(\dot{\chi}\dot{\phi} - \frac{\nabla \chi \cdot \nabla \phi}{a^2}\right) \, .
\end{equation}

The evolution of the scale factor is governed by the Friedmann constraint,
\begin{equation}
\label{eq:fconst}
    H^2 \equiv \left(\frac{\dot{a}}{a}\right)^2 = \frac{1}{3M^2_{\rm Pl}}\langle\rho\rangle,
\end{equation}
where angled-brackets denote averages over spatial FLRW slices.  For notational purposes, we decompose the total energy density into
\begin{equation}
\rho = \rho_\phi + \rho_\chi,
\label{eq:rhototal}
\end{equation}
where
\begin{equation}
\rho_\phi = \frac{1}{2}\dot{\phi}^2 + \frac{(\nabla\phi)^2}{2a^2} + V(\phi) \, ,
\end{equation}
and
\begin{equation}
\rho_\chi = \frac{e^{2\phi/\mu_W}}{2}\left(\dot{\chi}^2 + \frac{(\nabla\chi)^2}{a^2}\right) \, .
\end{equation}
We can also decompose the isotropic pressure in a similar way,
\begin{equation}
p = p_\phi + p_\chi
\end{equation}
where
\begin{equation}
p_\phi = \frac{1}{2}\dot{\phi}^2 - \frac{(\nabla\phi)^2}{6a^2} - V(\phi) \, ,
\end{equation}
and
\begin{equation}
p_\chi = \frac{e^{2\phi/\mu_W}}{2}\left(\dot{\chi}^2 - \frac{1}{3}\frac{(\nabla\chi)^2}{a^2}\right) \, .
\end{equation}

We want to point out that, in our notation, $\rho_\chi$ and $p_\chi$ both depend on $\phi$, therefore complicating the interpretation that these are the energy density and pressure of the axion (alone). This is, of course, a consequence of the kinetic structure of the axion; however, we retain this notation since these contributions to $\rho$ and $p$ derive from terms generated by the kinetic structure of $\phi$ and $\chi$, respectively. {\tt GABE} numerically evolves the classical equations of motion, Eqs.~\eqref{eq:phieom} and \eqref{eq:chieom}, alongside the Friedmann constraint, Eq.~\eqref{eq:fconst}.  The fields are treated completely nonlinearly. 

\subsection{Initial Conditions}

For our main simulations presented here, we fix $\mu_V=0.021\,M_{\rm Pl}$ and focus on $\mu_W=0.060\,M_{\rm Pl}$, which provides a useful regime for studying the effects of the kinetic interaction on the post-formation evolution of oscillons. This regime is numerically challenging because the amplified $\chi$ fluctuations undergo significant scattering into higher-$k$ modes. On a $128^3$ lattice with a box size of $L=15\,{\rm m^{-1}}$ and $\Delta t=L/(60N)$, the resulting power reaches the lattice ultraviolet cutoff, causing the simulation to become numerically unstable and terminate. 

All simulations, except for the $512^3$ simulation used for the resolution independence tests, employ lattices with $N^3 = 256^3$ grid points, a comoving box size $L = 15 \, {\rm m^{-1}}$, and periodic boundary conditions. We use the same random seed to initialize the fluctuations in all simulations. We choose a timestep $\Delta t = L/N/60$, which satisfies the Courant–Friedrichs–Lewy stability condition $\Delta t < L/(N\sqrt{3})$, and evolve the simulations until $t=500\,{\rm m^{-1}}$, by which time the scale factor has grown by approximately a factor of six.

Inhomogeneous fluctuations for both $\phi$ and $\chi$ are initialized in the Bunch-Davies vacuum. For each lattice mode $\mathbf{k}$,
\begin{equation}
\langle |\phi(\mathbf{k})|^2 \rangle = \frac{1}{2 a \omega_\phi} \, ,
\end{equation}
and
\begin{equation}
\langle |\chi(\mathbf{k})|^2 \rangle = \frac{1}{2 a \omega_\chi W(\bar{\phi})} \, ,
\end{equation}
where
\begin{equation}
\omega_\phi^2 = \left(\frac{k}{a}\right)^2 + m_{\mathrm{eff},\phi}^2 \, ,
\quad
\omega_\chi^2 = \left(\frac{k}{a}\right)^2 + m_{\mathrm{eff},\chi}^2 \, ,
\end{equation}
with $m_{\mathrm{eff},\phi}^2$ and $m_{\mathrm{eff},\chi}^2$ evaluated at the homogeneous background. The factor of $W(\bar{\phi})$ in the $\chi$ spectrum follows from the noncanonical kinetic term~\cite{Achucarro:2017ing,Linde:2018hmx,Kallosh:2022vha}.

At the beginning of the simulations, the curvature of the inflaton potential is slightly negative, with $m_{\mathrm{eff}}^2=V_{,\phi\phi}(\phi_0)\simeq-1.1344\times10^{-3}\,m^2$. We initialize the lattice simulations approximately half an $e$-folding before the end of inflation and choose $L=15\,{\rm m^{-1}}$, which ensures that the smallest nonzero lattice mode, $k_{\min}=2\pi/L$, satisfies $k_{\min}^2+m_{\mathrm{eff}}^2>0$ and is therefore not tachyonic at initialization. For $\mu_V=0.021\,M_{\rm Pl}$, the homogeneous field values used to initialize the simulations are $\phi_0=0.14237\,M_{\rm Pl}$ and $\chi_0=0$, with initial derivatives $\dot{\phi}_0=-7.8506\times10^{-9}\,M_{\rm Pl}^2$ and $\dot{\chi}_0=0$. Since the homogeneous component of $\chi$ and its time derivative vanish, the homogeneous background evolution used to determine these initial conditions is independent of $\mu_W$.

Because the lattice discretization includes a large number of ultraviolet modes whose physical momenta satisfy $k/a\gg H$, their vacuum contribution can constitute a non-negligible fraction of the initial energy density. To suppress this contribution, we impose a physical momentum cutoff when initializing the fluctuations. Specifically, we apply a spectral window that suppresses modes with physical momenta above $k_{\rm cut}$, where $k_{\rm phys}=k/a_{\rm ini}$ and $a_{\rm ini}=1$. Our main simulation uses a grid with $256^3$ points, with an additional $N = 512$ simulation used for resolution independence tests. At both resolutions, we take $k_{\rm cut}\simeq500\,H_{\rm ini}$, where $H_{\rm ini}$ is the homogeneous Hubble rate at initialization. This corresponds to $k_{\rm cut}\approx4.3\,m$. With this choice, the Hubble rate after the fluctuations are initialized differs from the homogeneous value by well below $1\%$. Using the same physical cutoff allows for easy comparisons between simulations.

\section{Results} \label{sec:results}

In this section, we analyze the impact of the dilatonic kinetic coupling on the stability of fully formed oscillons in the $\alpha$-attractor E-model and present the results of our nonlinear lattice simulations. We begin by studying the evolution of the field variances in Sec.~\ref{subsec:variance}. We find that $\mathrm{Var}(\phi)$ increases rapidly in both the coupled and uncoupled cases before reaching a maximum and gradually declining as the Universe expands. In the kinetically coupled case, shortly before $\mathrm{Var}(\chi)$ becomes comparable to and subsequently exceeds $\mathrm{Var}(\phi)$, $\mathrm{Var}(\phi)$ begins to deviate from its evolution in the uncoupled case and decrease more rapidly.

In Sec.~\ref{subsec:oscillonevolution}, we show that this transition roughly coincides with the onset of the decline in the energy fraction contained in regions identified as oscillons. We also generate three-dimensional energy density contour plots to characterize their spatial evolution. We then perform a series of diagnostics to characterize the dynamics underlying this behavior, including the evolution of the gradient energies in Sec.~\ref{subsec:gradient}, energy transfer to the axion field in Sec.~\ref{subsec:energytransfer}, and the evolution of the equation of state in Sec.~\ref{subsec:eos}. Finally, in Sec.~\ref{subsec:convergence}, we test the convergence of the energy fraction contained in oscillons and the evolution of the spatial structure of localized high density regions, as seen in the three-dimensional energy density contour plots, by comparing our results at $N = 256$ and $N = 512$ resolutions.

\subsection{Evolution of Field Variances} \label{subsec:variance}

\begin{figure}[htbp]
    \includegraphics[width=1.01\columnwidth]{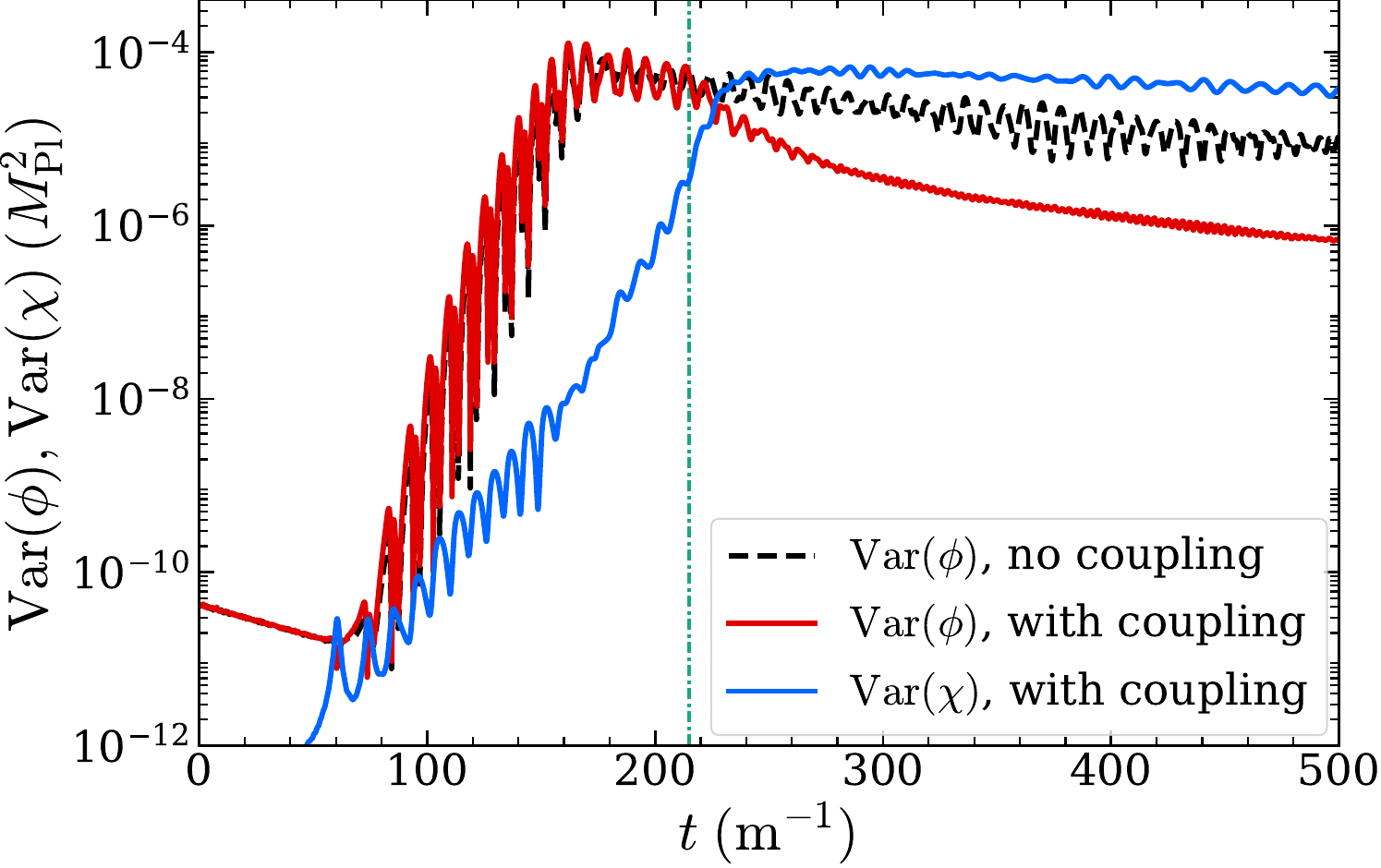}
    \caption{Time evolution of the field variances for $\mu_V=0.021 \, M_{\rm Pl}$ and $\mu_W=0.060 \, M_{\rm Pl}$ on a $256^3$ lattice. The black dashed curve shows $\mathrm{Var}(\phi)$ in the absence of coupling, while the red and blue solid curves show $\mathrm{Var}(\phi)$ and $\mathrm{Var}(\chi)$, respectively, when kinetic coupling is included. The rapid initial growth of $\mathrm{Var}(\phi)$ in both cases signals the development of large inflaton inhomogeneities that may subsequently form localized inflaton configurations. The vertical teal dot-dashed line marks $t\simeq215\,{\rm m^{-1}}$, after which $\mathrm{Var}(\phi)$ deviates from its evolution in the uncoupled case and decreases more rapidly, which suggests that the growing $\chi$ fluctuations affect the spatial structures of these localized configurations.}
    \label{fig:variance1}
\end{figure}

To explore how the kinetic interaction affects oscillon formation and their subsequent evolution, we first consider the field variances, which characterize the growth and evolution of the fluctuations in $\phi$ and $\chi$. Figure~\ref{fig:variance1} shows $\mathrm{Var}(\phi)$ in the absence of kinetic coupling (black dashed curve), as well as $\mathrm{Var}(\phi)$ (red solid curve) and $\mathrm{Var}(\chi)$ (blue solid curve) when the coupling is included.

In the absence of kinetic coupling, $\mathrm{Var}(\phi)$ grows rapidly after $t\sim80\,{\rm m^{-1}}$ and reaches a maximum of order $10^{-4}M_{\rm Pl}^2$. With kinetic coupling, $\mathrm{Var}(\phi)$ initially follows the uncoupled evolution closely, indicating that the interaction does not significantly affect the onset or early growth of inflaton fluctuations. In both cases, the rapid increase in $\mathrm{Var}(\phi)$ signals the development of large inflaton inhomogeneities that may correspond to the formation of localized inflaton configurations.

After $t\simeq215\,{\rm m^{-1}}$, marked by the vertical teal dot-dashed line, $\mathrm{Var}(\phi)$ in the coupled case begins to deviate from the uncoupled case and decrease more rapidly. This occurs shortly before $\mathrm{Var}(\chi)$ becomes comparable to, and then exceeds, $\mathrm{Var}(\phi)$. This correspondence in time between the growth of $\mathrm{Var}(\chi)$ and the faster decrease in $\mathrm{Var}(\phi)$ suggests that the kinetic interaction affects the spatial structure of the localized inflaton configurations.

Since the field variances are volume-averaged quantities, they alone cannot determine whether the inflaton inhomogeneities develop into oscillons and, if so, whether these oscillons remain stable or decay after $t\simeq215\,{\rm m^{-1}}$. We therefore compute the fraction of the total inflaton energy contained in high energy density regions, and generate three-dimensional density contours of the inflaton energy density to observe if oscillons form and how the kinetic interaction affects their structure and evolution.

\subsection{Oscillon Formation and Evolution} 
\label{subsec:oscillonevolution}

In this section, we present our three-dimensional lattice simulation results on the formation and evolution of oscillons with and without kinetic interaction. In Sec.~\ref{subsubsec:fractionalenergy}, we compute the fraction of total inflaton energy contained in regions identified as oscillons, $f_{\rm osc}$, to track the evolution of the fraction of inflaton energy contained in high energy density regions. We then generate three-dimensional energy density contours in Sec.~\ref{subsubsec:3dcontours} to visualize changes in their spatial structure.

\subsubsection{Energy Fraction in Oscillons} \label{subsubsec:fractionalenergy}

The evolution of the fraction of energy contained in localized high energy density regions provides our primary and most direct test of oscillon formation and stability. Unlike the field variance, which measures fluctuations across the entire lattice, this quantity specifically tracks the energy stored in the high density regions identified as oscillons. It can therefore indicate whether oscillons form and, if so, whether they remain stable or undergo decay.

We identify oscillons as high density regions by imposing the threshold
\begin{equation} \label{eq:threshold}
\rho_{\phi}(\mathbf{x},t)>4\langle\rho_{\phi}(t)\rangle \, ,
\end{equation}
where $\rho_{\phi}(\mathbf{x},t)$ is the local inflaton energy density and $\langle\rho_{\phi}(t)\rangle$ is its spatial average. This overdensity criterion provides a useful measure for identifying regions associated with oscillons~\cite{Lozanov:2017hjm,Mahbub:2023faw,Shafi:2024jig, Gardner:2026foj}. We define the fraction of the total inflaton energy contained in regions where the inflaton energy density is more than four times its spatial average as
\begin{equation}
f_{\rm osc}\equiv \frac{1}{N^3}\sum_{\rho_\phi > 4\langle\rho_\phi\rangle}\frac{\rho_\phi(\mathbf{x},t)}{\langle\rho_\phi \rangle}
\,.
\end{equation}
Here, both the numerator and denominator include only the inflaton energy density, $\rho_\phi$, and not the total energy density of the system as defined in Eq.~\eqref{eq:rhototal}. A decrease in $f_{\rm osc}$ would indicate that a progressively smaller fraction of the inflaton energy remains contained in regions above the density threshold defined in Eq.~\eqref{eq:threshold} and would therefore be consistent with oscillon decay.

\begin{figure}[htbp]
    \centering
    \includegraphics[width=1.01\columnwidth]{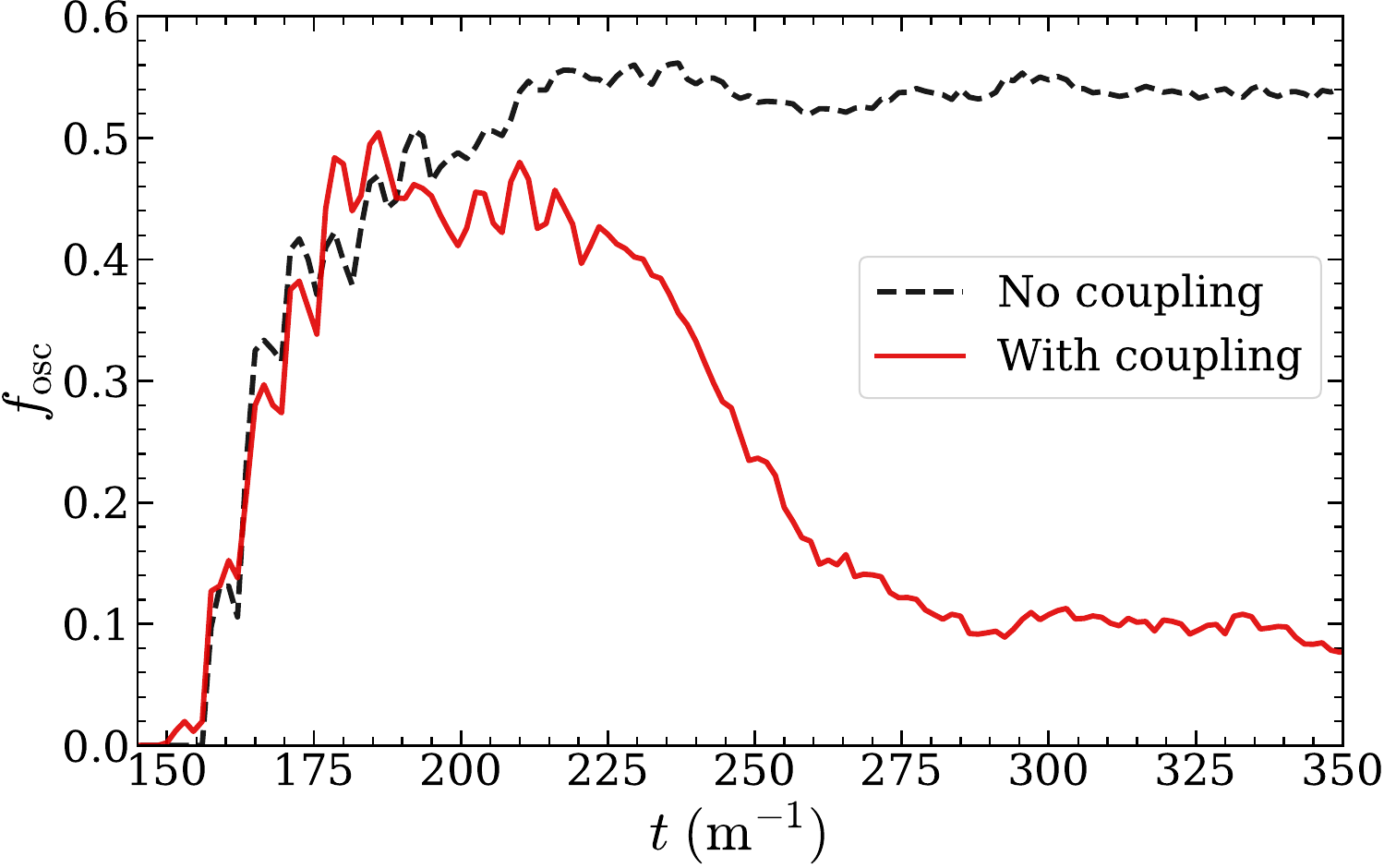}
    \caption{Evolution of the fraction of the total inflaton energy, $f_{\rm osc}$, contained in regions satisfying $\rho_{\phi}(\mathbf{x},t)>4\langle\rho_{\phi}(t)\rangle$ for the uncoupled (dashed, black) and coupled (solid, red) cases. Both simulations use a $256^3$ lattice with $\mu_V=0.021 \, M_{\rm Pl}$, while $\mu_W$ is set to $\mu_W=0.060 \, M_{\rm Pl}$ in the coupled case. The rapid increase in $f_{\rm osc}$ in both cases begins at $t\simeq155 \, {\rm m^{-1}}$, indicating the development of localized high density configurations consistent with oscillon formation. By $t\simeq180 \, {\rm m^{-1}}$, a substantial fraction of the inflaton energy is contained in oscillons, with $f_{\rm osc}$ reaching approximately 40--50\%. $f_{\rm osc}$ continues increasing in the uncoupled case before reaching a plateau at approximately 55\%, whereas in the coupled case it begins to decline sharply after $t\simeq220 \, {\rm m^{-1}}$, suggesting that the kinetic interaction induces oscillon decay.}
    \label{fig:oscillonfrac}
\end{figure}

Figure~\ref{fig:oscillonfrac} shows the evolution of $f_{\rm osc}$ for the coupled (red solid curve) and uncoupled (black dashed curve) cases. During the initial formation of oscillons, $f_{\rm osc}$ evolves similarly in both simulations. The growth of localized high density configurations begins at $t\simeq155 \, {\rm m^{-1}}$, and a substantial oscillon population is present by $t\simeq180 \, {\rm m^{-1}}$, when approximately 40--50\% of the inflaton energy is contained in the oscillons. In the absence of coupling, $f_{\rm osc}$ continues to increase, suggesting that additional oscillons continue to form, before reaching a plateau of approximately 55\%, consistent with the presence of stable oscillon configurations. 

In the kinetically coupled case, on the other hand, $f_{\rm osc}$ reaches a maximum of approximately 40--50\% and then begins to sharply decline. The decline begins at approximately $t\simeq220\,{\rm m^{-1}}$, roughly coinciding with the time after which \(\mathrm{Var}(\phi)\) decreases more rapidly in the coupled case than in the uncoupled case, as discussed in Sec.~\ref{subsec:variance} and shown in Fig.~\ref{fig:variance1}. This decline in $f_{\rm osc}$ shows that a progressively smaller fraction of the inflaton energy is contained in regions above the density threshold defined in Eq.~\eqref{eq:threshold}, suggesting the decay of oscillons. Because no comparable decline in $f_{\rm osc}$ occurs in the absence of kinetic coupling, this behavior suggests that the kinetic interaction plays a role in this decay.

\begin{figure*}[htbp]
\centering

\newcommand{\oscplot}[1]{
    \includegraphics[width=0.32\textwidth]{#1}
}
\newcommand{\rowlabel}[1]{
    \parbox[b][0.32\textwidth][c]{0.020\textwidth}{
        \centering
        \rotatebox[origin=c]{90}{\small\textbf{#1}}
    }}
\begin{tabular}{
    @{}c
    @{}c
    @{\hspace{0.002\textwidth}}c
    @{\hspace{0.002\textwidth}}c@{}
}
\rowlabel{No coupling}
&\oscplot{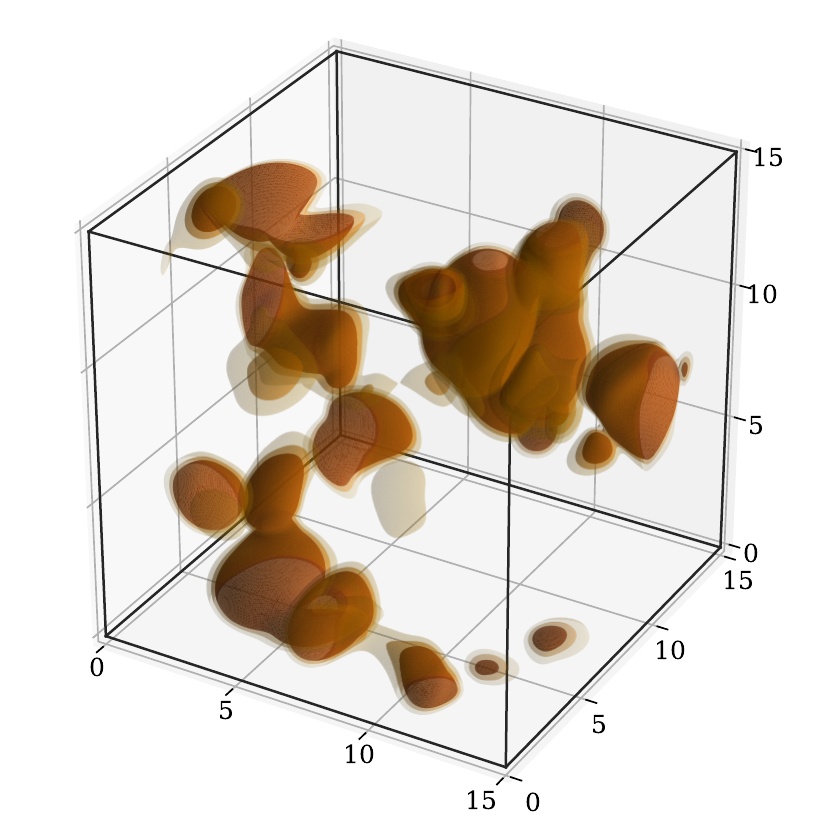} 
& \oscplot{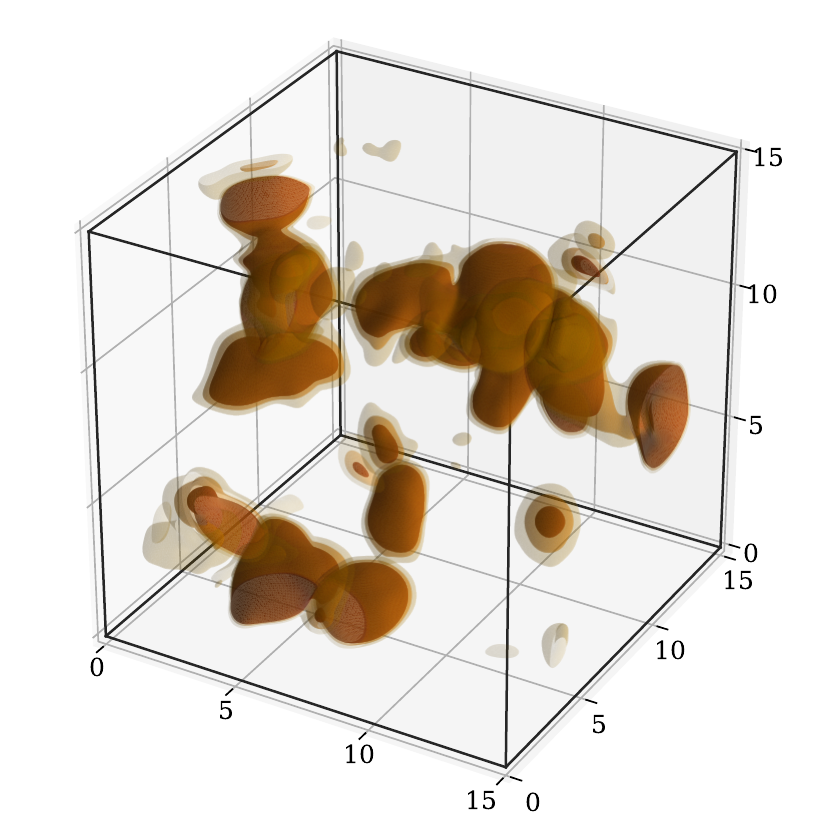} 
& \oscplot{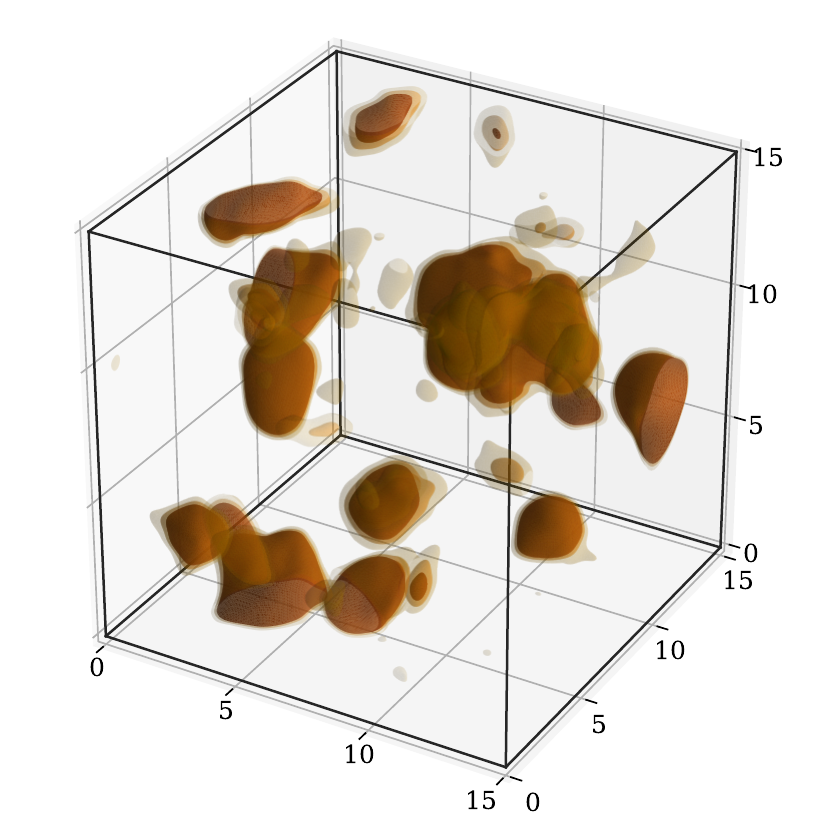}
\\[1.5mm]
\rowlabel{With coupling}
& \oscplot{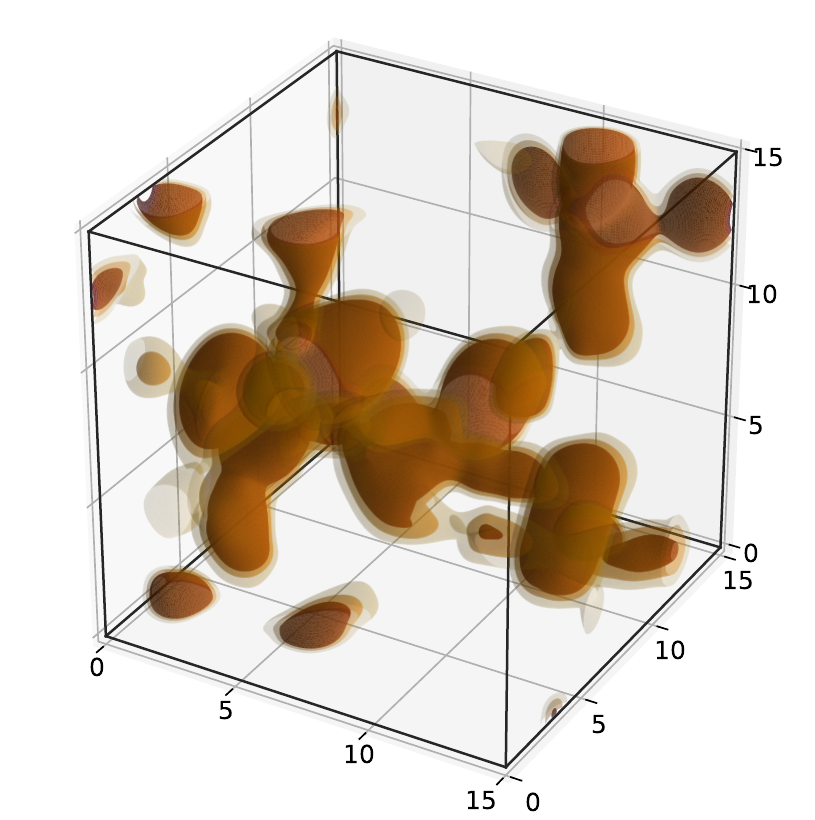}
& \oscplot{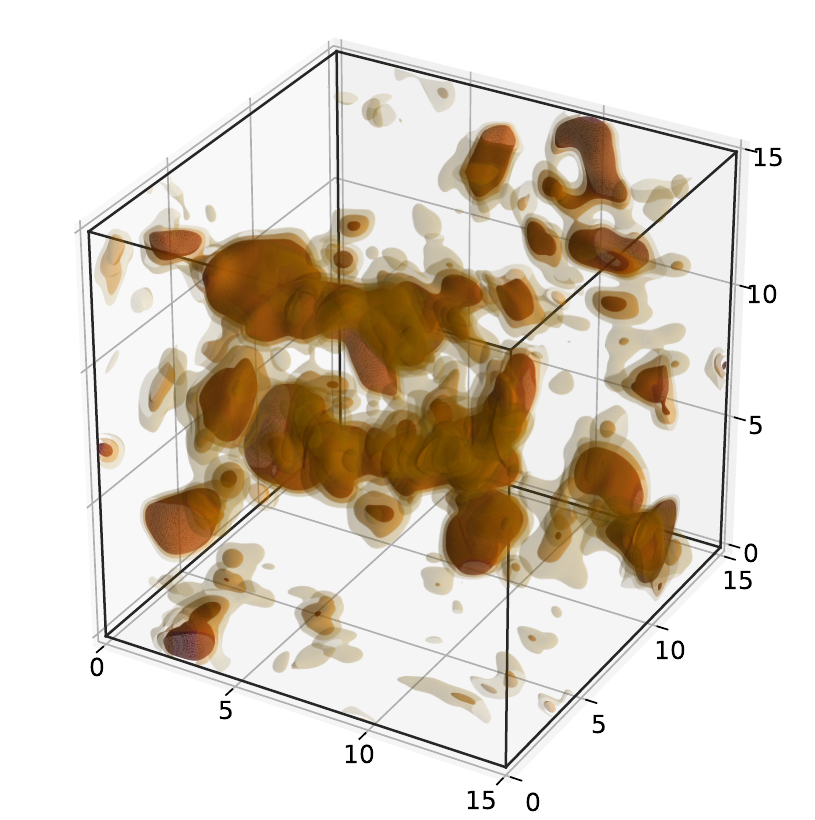}
& \oscplot{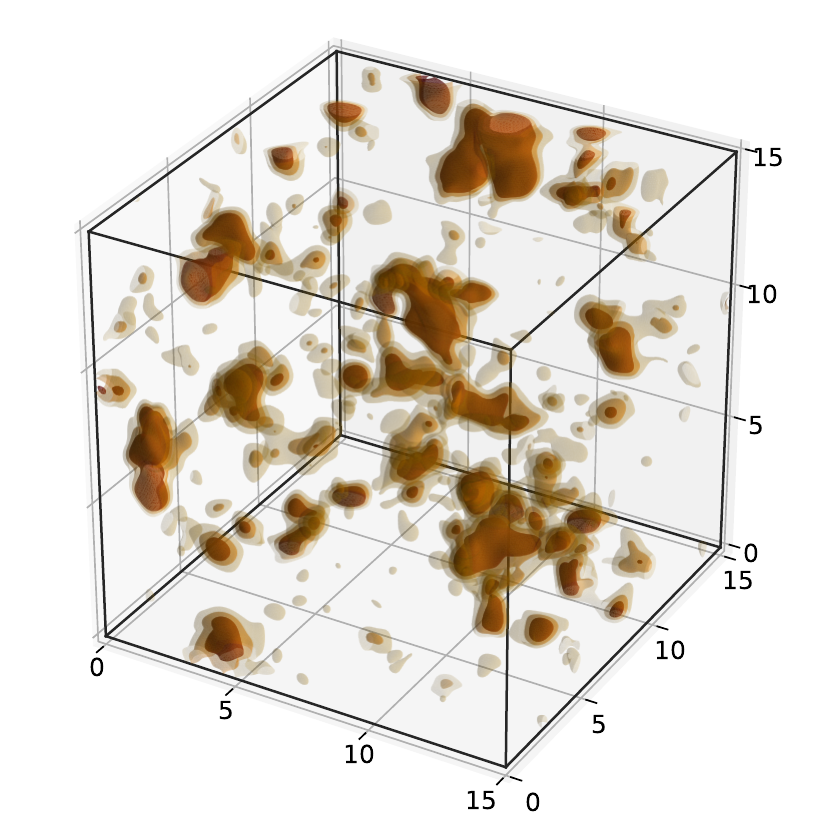}
\\[1mm]
&{\normalsize $t\simeq200\,{\rm m^{-1}}$}
&{\normalsize $t\simeq250\,{\rm m^{-1}}$}
&{\normalsize $t\simeq300\,{\rm m^{-1}}$}
\end{tabular}
\par\vspace{3mm}

\caption{Three-dimensional contours of the inflaton energy density on a $256^3$ lattice, with $\mu_V=0.021\,M_{\rm Pl}$ in both cases. The top row shows the uncoupled case, while the bottom row shows the kinetically coupled case with $\mu_W=0.060\,M_{\rm Pl}$. The left, middle, and right columns correspond to $t\simeq200\,{\rm m^{-1}}$, $250\,{\rm m^{-1}}$, and $300\,{\rm m^{-1}}$, respectively. Each box has a comoving length of $L=15\,{\rm m^{-1}}$. In both cases, the scale factor increases from approximately $3.4$ to $4.4$ over this interval, contributing a decrease of approximately $23\%$ in comoving size in addition to any changes caused by physical decay. The red, orange, and yellow contours correspond to $\rho_{\phi}=4\langle\rho_{\phi}\rangle$, $3\langle\rho_{\phi}\rangle$, and $2\langle\rho_{\phi}\rangle$, respectively, and enclose regions above these density thresholds. Oscillons are visible in both cases at $t\simeq200\,{\rm m^{-1}}$. In the uncoupled case, the oscillons show little qualitative change across the three snapshots, consistent with their stability. In the coupled case, the localized structures become progressively smaller at $t\simeq250\,{\rm m^{-1}}$ and appear as large density fluctuations by $t\simeq300\,{\rm m^{-1}}$. These changes, along with the absence of comparable changes in the uncoupled case, suggest the kinetic interaction induces oscillon decay.}
\label{fig:3d_oscillons}

\end{figure*}

\subsubsection{Spatial Structure of Localized Configurations} \label{subsubsec:3dcontours}

Figure~\ref{fig:3d_oscillons} directly visualizes the evolution of the localized inflaton configurations identified as oscillons. The red, orange, and yellow contours correspond to $\rho_{\phi}=4\langle\rho_{\phi}\rangle$, $3\langle\rho_{\phi}\rangle$, and $2\langle\rho_{\phi}\rangle$, respectively, and enclose regions exceeding these density thresholds. We select snapshots at $t\simeq200\,{\rm m^{-1}}$, $250\,{\rm m^{-1}}$, and $300\,{\rm m^{-1}}$ to compare the spatial structure of these localized configurations in the coupled and uncoupled cases before, during, and after the onset of the decline in $f_{\rm osc}$ at $t\simeq220\,{\rm m^{-1}}$. In each case, the box has a comoving side length of $L=15\,{\rm m^{-1}}$ and the scale factor increases from approximately $3.4$ to $4.4$ between $t=200\,{\rm m^{-1}}$ and $300\,{\rm m^{-1}}$. Since the plotted coordinates in Fig.~\ref{fig:3d_oscillons} are comoving, a localized density structure with constant physical size is expected to shrink as $a^{-1}$ while the lattice spacing stays fixed. The increase in the scale factor from approximately $3.4$ to $4.4$ contributes a decrease of approximately $23\%$ in the comoving sizes of the localized density configurations, in addition to any changes in their physical sizes if the oscillons decay. This effect is nearly the same in both cases, with small differences arising from their slightly different scale-factor evolution. 

The first snapshot, at $t\simeq200\,{\rm m^{-1}}$, corresponds to a time when a substantial oscillon population is already present, as indicated by the evolution of $f_{\rm osc}$ in Fig.~\ref{fig:oscillonfrac}. It also precedes $t\simeq220\,{\rm m^{-1}}$, after which $f_{\rm osc}$ begins to decline sharply in the kinetically coupled case. The snapshot at $t\simeq250\,{\rm m^{-1}}$ captures an intermediate stage between the onset of oscillon destabilization and the point at which $f_{\rm osc}$ begins to level off, while the final snapshot, at $t\simeq300\,{\rm m^{-1}}$, shows large fluctuations in $\rho_{\phi}/\langle \rho_{\phi} \rangle$ after $f_{\rm osc}$ has decreased to approximately $10\%$ and stays nearly constant.

The three-dimensional density contours show localized configurations consistent with oscillons in both cases at $t\simeq200\,{\rm m^{-1}}$. This indicates that the kinetic interaction does not prevent oscillon formation for the parameters considered here. In the uncoupled case (top row), although the comoving diameters of the oscillons are expected to decrease by about 23\% due to the expansion of the Universe, the density contours show little qualitative change across the three snapshots from $t\simeq200\,{\rm m^{-1}}$ to $t\simeq300\,{\rm m^{-1}}$, consistent with coherent, long-lived oscillons, as reported in previous studies of this class of models~\cite{Mahbub:2023faw,Aurrekoetxea:2023jwd,Bhoonah:2020oov, Gardner:2026foj}.

In the coupled case (bottom row), the snapshots at $t\simeq250\,{\rm m^{-1}}$ and $t\simeq300\,{\rm m^{-1}}$ show progressively smaller, less extended regions of inflaton energy density, suggesting that these regions are large density fluctuations rather than coherent, stable oscillons. The observed transition of the oscillon structures into density fluctuations in the presence of the kinetic interaction and the absence of comparable changes in the uncoupled case between $t\simeq200\,{\rm m^{-1}}$ and $t\simeq300\,{\rm m^{-1}}$ further suggest that the kinetic interaction induces oscillon decay.

\subsection{Energy Transfer to the $\chi$ Field}
\label{subsec:energytransfer}

Oscillon decay through the kinetic interaction is expected to deposit energy into the $\chi$ field. We therefore track the fraction of the total energy in $\chi$. The local $\chi$ energy density is
\begin{equation}
\rho_{\chi} = \frac{W(\phi)}{2}\dot{\chi}^{\,2} + \frac{W(\phi)}{2a^2} (\boldsymbol{\nabla}\chi)^2.
\end{equation}
We note that, in our notation, $\rho_\chi$ depends on $\phi$ through the kinetic coupling and therefore includes a contribution from the interaction between the two fields. We quantify the energy transferred into $\chi$ using
\begin{equation}
\frac{\langle\rho_{\chi}\rangle}{\langle\rho\rangle} \, ,
\end{equation}
where the angle brackets denote a spatial average over the lattice, $\langle\rho_{\chi}\rangle$ is the average $\chi$ energy density, and $\langle\rho\rangle=\langle\rho_{\phi}\rangle+\langle\rho_{\chi}\rangle$ is the average total energy density of the system. The ratio $\langle\rho_{\chi}\rangle/\langle\rho\rangle$ therefore measures the fraction of the total energy in $\chi$.

\begin{figure}[htbp]
    \centering
    \includegraphics[width=\columnwidth]{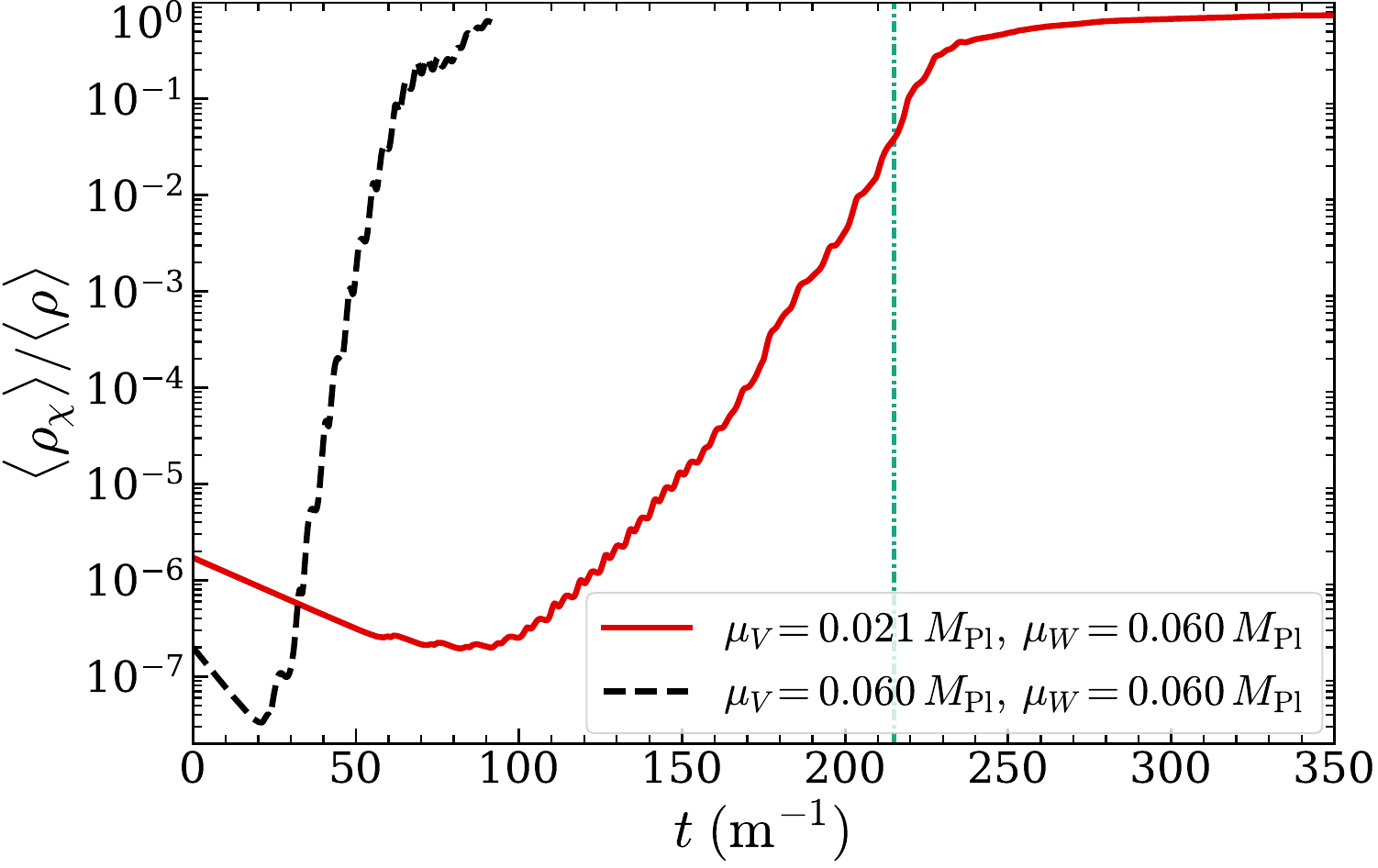}
    \caption{Evolution of the fraction of the total energy in $\chi$, $\langle\rho_{\chi}\rangle/\langle\rho\rangle$, for $\mu_V=0.021\,M_{\rm Pl}, \, \mu_W=0.060\,M_{\rm Pl}$ (solid, red) and $\mu_V=\mu_W=0.060\,M_{\rm Pl}$ (dashed, black). The $\chi$ energy fraction initially remains negligible before increasing by several orders of magnitude. In the $\mu_V=0.021\,M_{\rm Pl}, \mu_W=0.060\,M_{\rm Pl}$ case, it reaches approximately $75\%$ by $t\simeq350\,{\rm m^{-1}}$, whereas for $\mu_V=\mu_W=0.060\,M_{\rm Pl}$, the growth occurs much earlier, reaching approximately $70\%$ by $t\simeq90\,{\rm m^{-1}}$. The vertical teal dot-dashed line marks $t\simeq215\,{\rm m^{-1}}$, after which $\mathrm{Var}(\phi)$ in the $\mu_V=0.021\,M_{\rm Pl}, \, \mu_W=0.060\,M_{\rm Pl}$ case decreases more rapidly than in the uncoupled case. The growth of $\langle\rho_{\chi}\rangle/\langle\rho\rangle$ shows efficient energy transfer into $\chi$; however, this evolution alone does not establish that the transferred energy originates from decaying oscillons. The kinetic coupling may instead destabilize the oscillons and redistribute their energy within the $\phi$ sector.}
    \label{fig:rhoxrho}
\end{figure}

Figure~\ref{fig:rhoxrho} shows the evolution of $\langle\rho_{\chi}\rangle/\langle\rho\rangle$ for $\mu_V=0.021\,M_{\rm Pl}, \, \mu_W=0.060\,M_{\rm Pl}$ (red solid curve). For comparison, we also include the evolution for $\mu_V=\mu_W=0.060\,M_{\rm Pl}$ (black dashed curve) with $m=1.4602\times10^{-5}\,M_{\rm Pl}$ and initialized approximately half an $e$-folding before the end of inflation with the homogeneous field value $\phi_0=0.29010\,M_{\rm Pl}$ and initial derivative $\dot{\phi}_0=-5.6974\times10^{-8}\,M_{\rm Pl}^2$. For the $\mu_V=0.021\,M_{\rm Pl}, \, \mu_W=0.060\,M_{\rm Pl}$ case, the $\chi$ energy fraction remains negligible at early times before increasing rapidly after $t\simeq100\,{\rm m^{-1}}$ and reaching approximately $75\%$ by $t\simeq350\,{\rm m^{-1}}$. In comparison, the growth for the $\mu_V=\mu_W=0.060\,M_{\rm Pl}$ case occurs much earlier, with the fraction reaching approximately $70\%$ by $t\simeq90\,{\rm m^{-1}}$. This increase by several orders of magnitude in both cases indicates efficient energy transfer into $\chi$. The evolution of $\langle\rho_\chi\rangle/\langle\rho\rangle$ for $\mu_V=\mu_W=0.060\,M_{\rm Pl}$ qualitatively agrees with that reported in Ref.~\cite{Adshead:2023nhk} for $\mu=0.0602\,M_{\rm Pl}$. As in their results, our simulation terminates early due to significant scattering into higher-$k$ modes. The lower initial value of $\langle\rho_\chi\rangle/\langle\rho\rangle$ in our simulations results from the suppression of ultraviolet vacuum contributions by the initialization cutoff, $k_{\rm cut}=500\,H_{\rm ini}$.

\subsection{Evolution of Gradient Energy} \label{subsec:gradient}

To further characterize the observed oscillon decay and the associated field dynamics, we compute and plot the gradient energies of the $\phi$ and $\chi$ fields separately, along with their total contribution. Since oscillons are spatially localized inflaton configurations, their decay may be reflected in the evolution of the inflaton gradient energy, $G_{\phi}$. Similarly, the growth of spatial inhomogeneities in $\chi$ may be reflected in its gradient energy, $G_{\chi}$. Comparing these contributions during oscillon decay may help characterize the changes in the spatial structure of both fields.

The gradient-energy densities are defined as
\begin{equation}
G_{\phi} \equiv 
\frac{1}{2a^2}\left\langle(\nabla\phi)^2\right\rangle,
\end{equation}
and
\begin{equation}
G_{\chi} \equiv 
\frac{1}{2a^2}\left\langle W(\phi)(\nabla\chi)^2\right\rangle,
\end{equation}
where the angle brackets denote a spatial average over the lattice and $W(\phi)$ is evaluated locally. The total gradient-energy density is then
\begin{equation}
G_{\mathrm{tot}} \equiv 
G_{\phi}+G_{\chi}.
\end{equation}

\begin{figure}[t]
    \centering
    \includegraphics[width=\columnwidth]{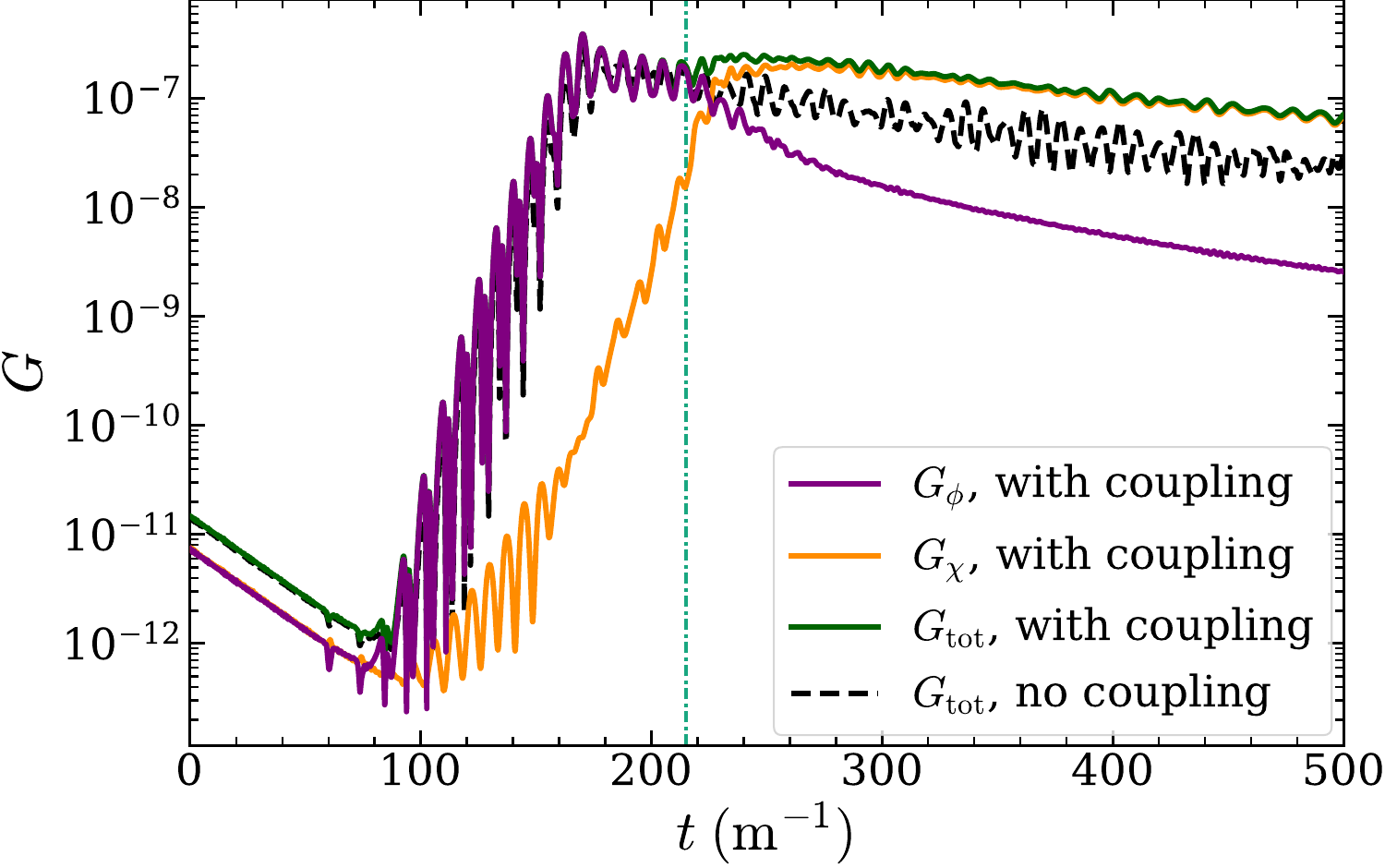}
    \caption{Evolution of the gradient-energy densities in the coupled and uncoupled cases. In the coupled case, the inflaton contribution, $G_{\phi}$, is shown in purple, the axion contribution, $G_{\chi}$, in orange, and the total gradient energy, $G_{\mathrm{tot}}$, in green. The total gradient energy in the uncoupled case is shown in dashed black. The vertical teal dot-dashed line marks $t\simeq215 \, {\rm m^{-1}}$, when $\mathrm{Var}(\phi)$ in the coupled case begins to deviate from its evolution in the uncoupled case, approximately coinciding with the onset of the decline in $f_{\rm osc}$. Shortly afterward, $G_{\chi}$ is comparable to $G_{\phi}$ and begins to drive a significant increase in $G_{\mathrm{tot}}$. This coincidence in time and the absence of similar behavior in the uncoupled case suggest a correlation between the growth of spatial inhomogeneities in $\chi$ and the observed oscillon decay.}
    \label{fig:gradient_energy}
\end{figure}

This decomposition allows us to track the evolution of $G_{\phi}$ and $G_{\chi}$ separately. Figure~\ref{fig:gradient_energy} shows $G_{\phi}$ (purple solid), $G_{\chi}$ (orange solid), and $G_{\mathrm{tot}}$ (green solid) in the coupled case, as well as $G_{\mathrm{tot}}$ (black dashed) in the uncoupled case. At early times, $G_{\mathrm{tot}}$ in the coupled case is dominated, as expected, by the inflaton gradient-energy contribution, $G_{\phi}$, while the axion contribution, $G_{\chi}$, remains subdominant.

The vertical teal dot-dashed line marks $t\simeq215 \, {\rm m^{-1}}$, when $\mathrm{Var}(\phi)$ in the coupled case begins to deviate from its evolution in the uncoupled case. Around the same time ($t\simeq225\,{\rm m^{-1}}$), $G_{\chi}$ is comparable to $G_{\phi}$ and drives a significant increase in $G_{\mathrm{tot}}$. This coincidence in time, along with the absence of similar behavior in the uncoupled case, suggests a correlation between the growth of spatial inhomogeneities in $\chi$ and the observed oscillon decay. 

\subsection{Evolution of Equation of State} \label{subsec:eos}

To determine if the decay of oscillons is accompanied by a change in the bulk evolution of the system, we compute the evolution of the total equation of state parameter, $w_{\mathrm{tot}}$. Because the $\phi$ and $\chi$ fields exchange energy through the kinetic interaction, their energy densities are not separately conserved. We therefore consider the total energy density and pressure of the combined system.

\begin{figure}[t]
    \centering
    \includegraphics[width=\columnwidth]{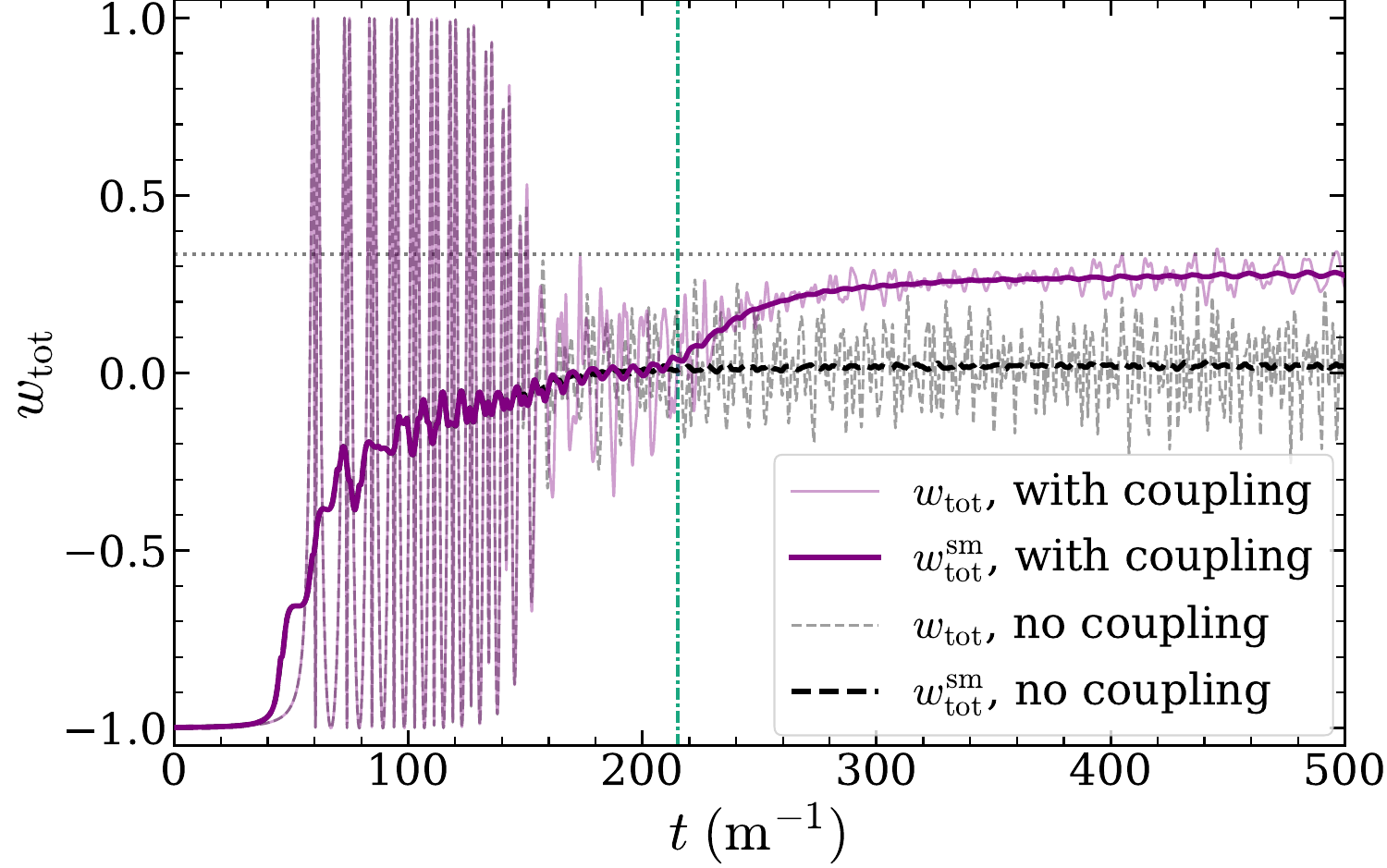}
    \caption{Evolution of the total equation of state parameter in the coupled (purple solid curves) and uncoupled (black dashed curves) cases. The thin and thick curves show the instantaneous values, $w_{\mathrm{tot}}$, and their smoothed counterparts, $w_{\mathrm{tot}}^{\mathrm{sm}}$, respectively. The horizontal dotted line marks the radiation value, $w=1/3$, while the vertical teal dot-dashed line marks $t\simeq215\,{\rm m^{-1}}$, after which $\mathrm{Var}(\phi)$ decreases more rapidly in the coupled case than in the uncoupled case. Both cases evolve from an initially potential-dominated state, $w_{\mathrm{tot}}\simeq-1$, toward approximately matter-like behavior. After $t\simeq215\,{\rm m^{-1}}$, the coupled $w_{\mathrm{tot}}^{\mathrm{sm}}$ exhibits a significant rise before leveling off slightly below $1/3$ until the end of the plotted interval.}
    \label{fig:eos}
\end{figure}

The total energy density and pressure are given by
\begin{equation}
\begin{aligned}
\rho_{\mathrm{tot}}
={}&\frac{1}{2}\dot{\phi}^{2}+\frac{1}{2a^{2}}(\nabla\phi)^{2}+V(\phi) \\
&+\frac{W(\phi)}{2}\left[\dot{\chi}^{2}+\frac{(\nabla\chi)^{2}}{a^{2}}\right]
\end{aligned}
\end{equation}
and
\begin{equation}
\begin{aligned}
p_{\mathrm{tot}}
={}&\frac{1}{2}\dot{\phi}^{2}-\frac{1}{6a^{2}}(\nabla\phi)^{2}-V(\phi) \\&+\frac{W(\phi)}{2}\left[\dot{\chi}^{2}-\frac{(\nabla\chi)^{2}}{3a^{2}}\right].
\end{aligned}
\end{equation}
The total equation of state parameter is defined using the spatially
averaged energy density and pressure:
\begin{equation}
w_{\mathrm{tot}}(t)
\equiv
\frac{\left\langle p_{\mathrm{tot}}(t)\right\rangle}
{\left\langle\rho_{\mathrm{tot}}(t)\right\rangle}.
\end{equation}
To make the evolution more apparent, we also compute a moving average of $w_{\mathrm{tot}}$, denoted by $w_{\mathrm{tot}}^{\mathrm{sm}}$. Figure~\ref{fig:eos} shows the instantaneous total equation of state parameter, $w_{\mathrm{tot}}$, and its smoothed counterpart, $w_{\mathrm{tot}}^{\mathrm{sm}}$, in the coupled case (solid, purple). We also include the uncoupled case evolution for comparison (dashed, black). The vertical teal dot-dashed line marks $t\simeq215 \, {\rm m^{-1}}$, after which $\mathrm{Var}(\phi)$ decreases more rapidly in the coupled case than in the uncoupled case, coinciding approximately with the onset of the decrease in $f_{\rm osc}$. Initially, the system is potential dominated, with $w_{\mathrm{tot}}\simeq-1$. As the inflaton field approaches the minimum of its potential and begins to oscillate, the instantaneous equation of state develops large oscillations. 

As the evolution proceeds, $w_{\mathrm{tot}}^{\mathrm{sm}}$ approaches approximately zero, indicating matter-like bulk evolution. At later times, the coupled $w_{\mathrm{tot}}^{\mathrm{sm}}$ rises from its approximately matter-like value, with a sharp increase after $t\simeq215\,{\rm m^{-1}}$, before leveling off slightly below the radiation value, $w=1/3$, likely due to inflaton energy density fluctuations, consistent with the results in Ref.~\cite{Adshead:2023nhk} where oscillon formation is suppressed by the kinetic interaction. In the uncoupled case, on the other hand, the equation of state remains close to $w_{\mathrm{tot}}^{\mathrm{sm}}\simeq0$ throughout the remaining plotted simulation interval, indicating a continued matter-dominated phase consistent with the presence of stable oscillons. 

\subsection{Resolution Independence Test}
\label{subsec:convergence}

Oscillons are spatially localized structures with large field gradients; therefore, their spatial profiles must remain sufficiently resolved on the three-dimensional lattice to reliably characterize their decay or destabilization. To check whether the observed decay or destabilization is physical or a numerical effect, we first compare our results for $f_{\rm osc}$ and the three-dimensional energy density contours between simulations with $N=256$ and $N=512$. In particular, we are interested in determining if the timing of the onset of oscillon destabilization depends on the lattice resolution, which would indicate that it is linked to the numerical system, rather than the physical one. Both simulations use the same model parameters and comoving box size, $L=15\,{\rm m^{-1}}$, with $\Delta t=L/(60N)$, and the same physical momentum cutoff, $k_{\rm cut}=500\,H_{\rm ini}$, is applied when initializing the fluctuations.

\begin{figure}[htbp]
    \centering
    \includegraphics[width=1.01\columnwidth]{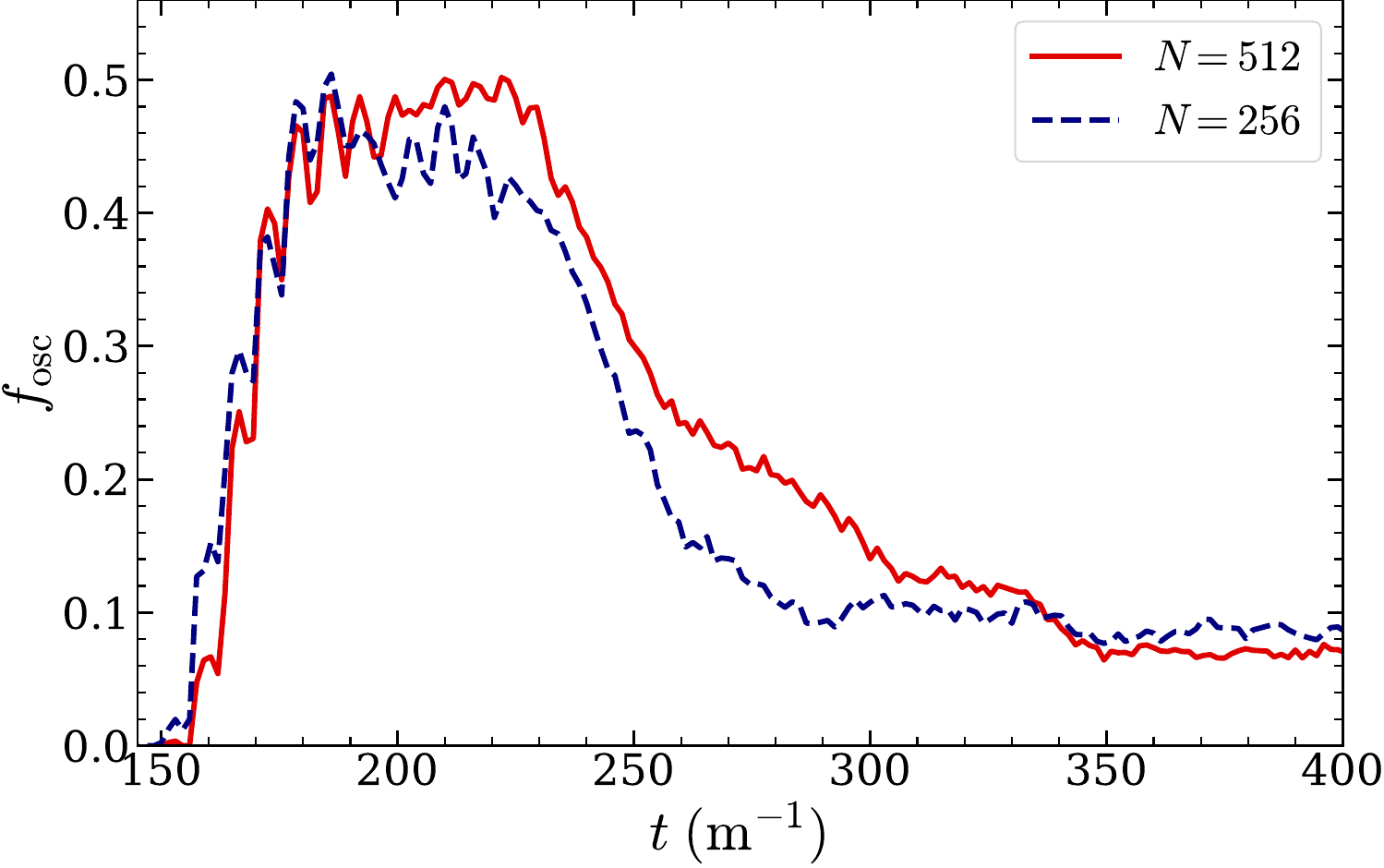}
    \caption{Evolution of the fraction of the total inflaton energy, $f_{\rm osc}$, contained in regions satisfying $\rho_{\phi}(\mathbf{x},t)>4\langle\rho_{\phi}(t)\rangle$ in the kinetically coupled case at $N=256$ (blue dashed curve) and $N=512$ (red solid curve) lattice resolutions, with $\mu_V=0.021\,M_{\rm Pl}$ and $\mu_W=0.060\,M_{\rm Pl}$ at both resolutions. The timing of oscillon formation is well converged, followed by a decline in $f_{\rm osc}$ starting at $t\simeq220$--$230\,{\rm m^{-1}}$. At both resolutions, $f_{\rm osc}$ approaches a plateau near $10\%$ due to large fluctuations in $\rho_\phi/ \langle\rho_\phi \rangle$.}
    \label{fig:oscillonfrac_convergence}
\end{figure}

Figure~\ref{fig:oscillonfrac_convergence} compares the evolution of $f_{\rm osc}$ in the $256^3$ (blue dashed curve) and $512^3$ (red solid curve) simulations, using the same energy density threshold, $\rho_\phi>4\langle\rho_\phi\rangle$, at $N=256$ and $N=512$ resolutions. The comparison shows that at both resolutions $f_{\rm osc}$ initially grows to approximately $40$--$50\%$, indicating that the timing of oscillon formation is well converged. At both resolutions, $f_{\rm osc}$ also shows a similar plateau before beginning to decline at $t\simeq220$--$230\,{\rm m^{-1}}$. Thus, this test for resolution independence shows that the decline in $f_{\rm osc}$ and the timing of the onset of oscillon decay are both independent of lattice resolution. 

\begin{figure*}[htbp]
\centering
\newcommand{\oscplot}[1]{%
    \includegraphics[width=0.32\textwidth]{#1}%
}
\newcommand{\rowlabel}[1]{%
    \parbox[b][0.32\textwidth][c]{0.020\textwidth}{%
        \centering
        \rotatebox[origin=c]{90}{\small\textbf{#1}}%
    }}
\begin{tabular}{
    @{}c
    @{}c
    @{\hspace{0.002\textwidth}}c
    @{\hspace{0.002\textwidth}}c@{}
}
\rowlabel{$N = 256$}
& \oscplot{oscillons_coup_t=200.pdf}
& \oscplot{oscillons_coup_t=250.pdf}
& \oscplot{oscillons_coup_t=300.pdf}
\\[1.5mm]
\rowlabel{$N = 512$}
& \oscplot{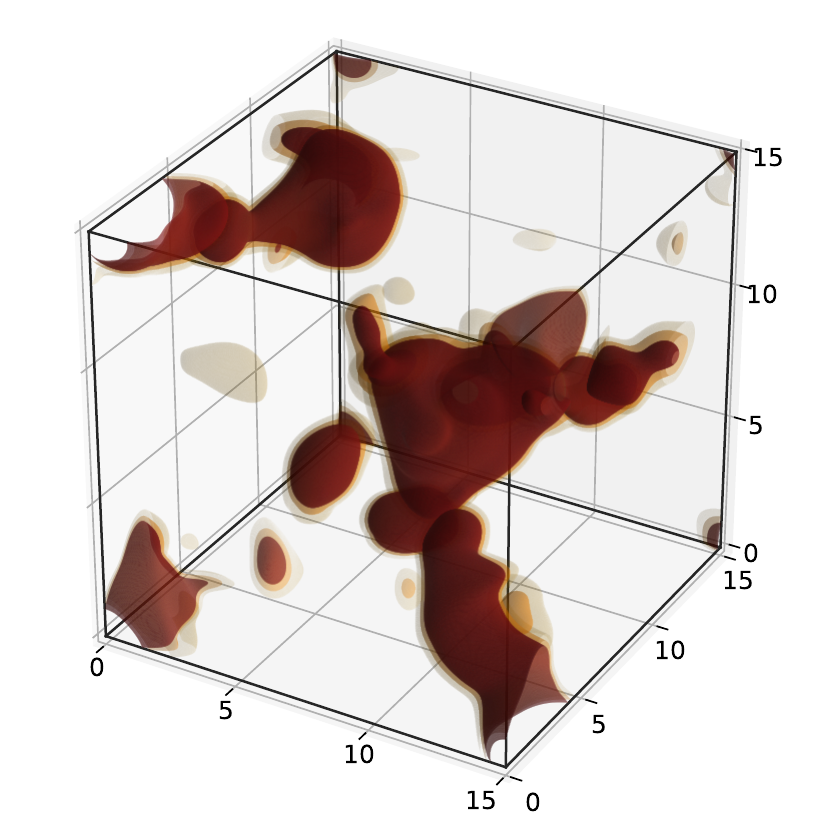}
& \oscplot{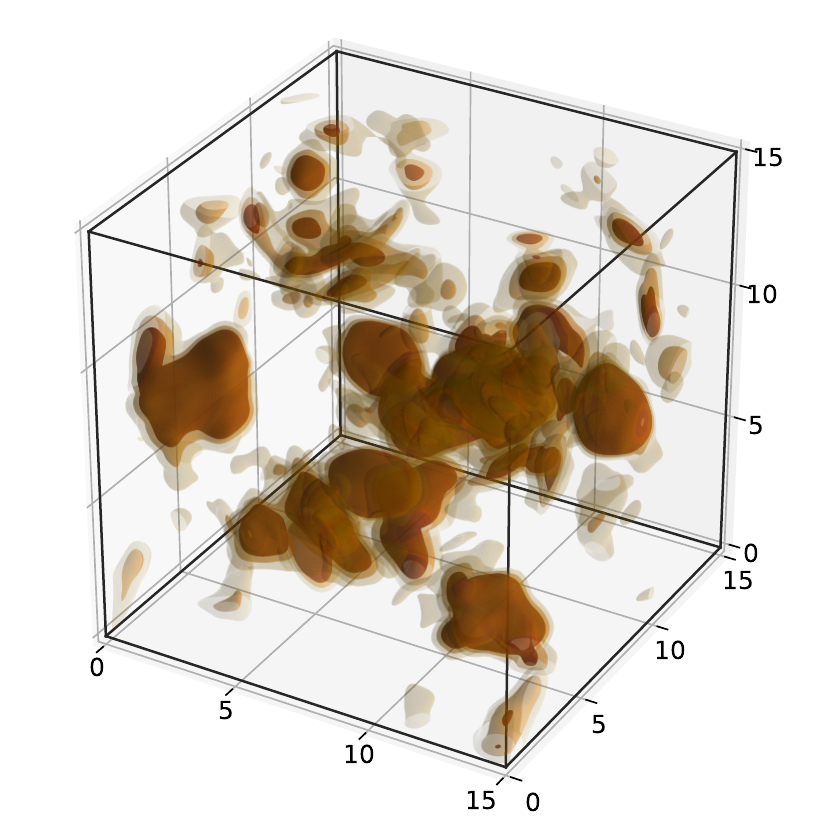}
& \oscplot{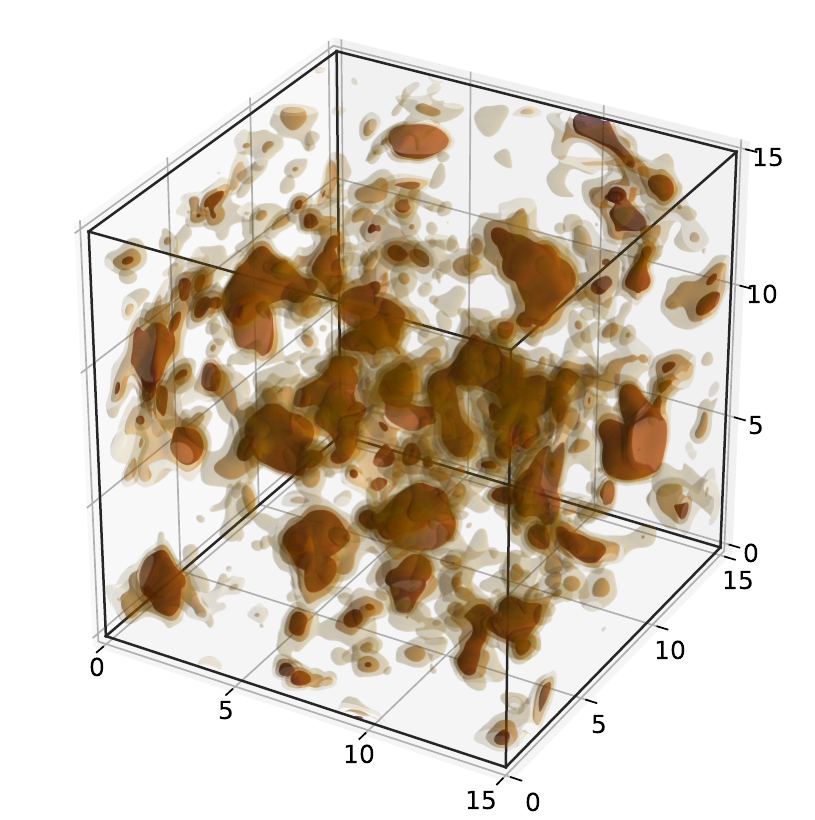}
\\[1mm]
&{\normalsize $t\simeq200\,{\rm m^{-1}}$}
&{\normalsize $t\simeq250\,{\rm m^{-1}}$}
&{\normalsize $t\simeq300\,{\rm m^{-1}}$}
\end{tabular}
\par\vspace{3mm}

\caption{Comparison of three-dimensional inflaton energy density contours in the kinetically coupled case at $N=256$ (top row) and $N=512$ (bottom row) lattice resolutions, with $\mu_V=0.021\,M_{\rm Pl}$ and $\mu_W=0.060\,M_{\rm Pl}$. The columns correspond to $t\simeq200\,{\rm m^{-1}}$, $250\,{\rm m^{-1}}$, and $300\,{\rm m^{-1}}$, respectively. Each box has a comoving side length of $L=15\,{\rm m^{-1}}$. The red, orange, and yellow contours correspond to $\rho_\phi=4\langle\rho_\phi\rangle$, $3\langle\rho_\phi\rangle$, and $2\langle\rho_\phi\rangle$, respectively. Both resolutions show fully formed oscillons at $t\simeq200\,{\rm m^{-1}}$ and smaller high density structures at $t\simeq250\,{\rm m^{-1}}$. By $t\simeq300\,{\rm m^{-1}}$, large fluctuations in $\rho_\phi/ \langle\rho_\phi \rangle$ are visible. The similar qualitative evolution of the spatial structures suggests that the observed oscillon decay or destabilization is a physical effect rather than numerical.}
\label{fig:3d_oscillons_convergence}
\end{figure*}

We next compare the three-dimensional inflaton energy density contours in Fig.~\ref{fig:3d_oscillons_convergence}. The red, orange, and yellow contours correspond to $\rho_\phi=4\langle\rho_\phi\rangle$, $3\langle\rho_\phi\rangle$, and $2\langle\rho_\phi\rangle$, respectively. Both rows show the kinetically coupled case, with $256^3$ resolution in the top row and $512^3$ resolution in the bottom. Oscillons have fully formed by $t\simeq200\,{\rm m^{-1}}$, and the $512^3$ simulation shows more prominent red contours than the $256^3$ simulation, corresponding to the highest density threshold, $\rho_\phi=4\langle\rho_\phi\rangle$. By $t\simeq250\,{\rm m^{-1}}$, smaller high density structures are visible, and large fluctuations in $\rho_\phi/ \langle\rho_\phi \rangle$ appear by $t\simeq300\,{\rm m^{-1}}$. We observe the same evolution at both resolutions, supporting the interpretation that the observed oscillon decay or destabilization is a physical effect. The slightly later decline at $N=512$ may be due to differences in the initial fluctuation realization since the resolutions are different.

\section{Summary and Discussion}
\label{sec:summary}

Oscillons can form during preheating across a wide range of inflationary potentials, particularly those with attractive self-interactions. Because long-lived oscillons behave effectively as nonrelativistic matter, with an equation of state $w\simeq0$, they can prolong a matter-like phase after inflation. If they contain a substantial fraction of the total energy density, this energy must eventually be transferred to relativistic degrees of freedom for reheating to complete. In this work, we investigate oscillon formation and subsequent evolution in an E-model $\alpha$-attractor scenario with a dilatonic kinetic coupling between the inflaton and an ultralight axion. We introduce two independent parameters, $\mu_V$ and $\mu_W$, which govern the inflaton potential and kinetic coupling, respectively. Using nonlinear three-dimensional lattice simulations with {\tt GABE}, we compare the coupled and uncoupled cases for $\mu_V=0.021\,M_{\rm Pl}$, with $\mu_W=0.060\,M_{\rm Pl}$ in the coupled case.

The field variance $\mathrm{Var}(\phi)$ initially evolves similarly in both simulations but decreases more rapidly in the coupled case after $t\simeq215\,{\rm m^{-1}}$. To characterize the localized configurations associated with this evolution, we then compute $f_{\rm osc}$, the fraction of inflaton energy contained in regions satisfying $\rho_\phi>4\langle\rho_\phi\rangle$. Oscillons initially form in both cases. In the uncoupled case, $f_{\rm osc}$ reaches approximately $50$--$55\%$ and remains nearly constant. In the coupled case, it reaches approximately $40$--$50\%$ before declining sharply after $t\simeq220\,{\rm m^{-1}}$ and leveling off near $10\%$ after $t\simeq300\,{\rm m^{-1}}$ due to large fluctuations in $\rho_{\phi}/\langle \rho_{\phi} \rangle$. 

To characterize the dynamics accompanying these changes, we also compute the evolution of the $\chi$ energy fraction, the gradient energies, and the total equation of state. The $\chi$ energy fraction reaches approximately $75\%$ by $t\simeq350\,{\rm m^{-1}}$, demonstrating efficient kinetic preheating. For comparison, we include the $\mu_V=\mu_W=0.060\,M_{\rm Pl}$ case where the growth occurs much earlier, reaching approximately $70\%$ by $t\simeq90\,{\rm m^{-1}}$ before the simulation terminates. Although $\langle\rho_{\chi}\rangle/\langle\rho\rangle$ grows as energy is deposited into $\chi$, we see no distinct feature, such as a sharp increase or change in slope, at or after the onset of the decline in $f_{\rm osc}$ at $t\simeq220\,{\rm m^{-1}}$ that identifies decaying oscillons as the source of this energy. Additionally, the $\chi$ energy fraction grows similarly in a regime where the kinetic interaction suppresses oscillon formation. The observed growth of $\langle\rho_{\chi}\rangle/\langle\rho\rangle$ alone therefore cannot distinguish between energy transfer from the homogeneous inflaton condensate and that from decaying oscillons, and thus does not establish direct energy transfer from oscillons to $\chi$. The gradient-energy evolution shows that $G_\chi$ grows and dominates $G_{\rm tot}$ after $t\simeq215\,{\rm m^{-1}}$. However, as in Sec.~\ref{subsec:energytransfer}, there are no distinct features in $G_\chi$ that suggest that oscillons decay directly into $\chi$. It is therefore possible that the kinetic interaction instead destabilizes the oscillons, redistributing their energy into the $\phi$ sector rather than transferring it directly to the $\chi$ sector.

To check the numerical robustness of the observed changes, we test whether our results converge at a higher resolution. We compare $f_{\rm osc}$ and three-dimensional energy density contours at $N=256$ and $N=512$ resolutions. The timing of oscillon formation is well converged, and both simulations show a decline in $f_{\rm osc}$ beginning at approximately $t\simeq220$--$230\,{\rm m^{-1}}$. The contours at $t\simeq200$, $250$, and $300\,{\rm m^{-1}}$ also show similar qualitative evolution. Thus, the observed oscillon decay is robust against increasing the resolution, supporting the interpretation that it is a physical effect rather than numerical caused by insufficient resolution.

We also compare the physical lattice spacing with the estimated oscillon diameters. As discussed in our previous work (see Ref.~\cite{Gardner:2026foj}), on a fixed comoving lattice, the physical lattice spacing increases as the Universe expands, reducing the number of grid cells across an oscillon of fixed physical size. Insufficient resolution may produce an apparent decrease in the energy contained in oscillons, which could be misinterpreted as physical oscillon decay. At $t\simeq200$, $250$, and $300\,{\rm m^{-1}}$, the physical lattice spacing is approximately $0.20$, $0.23$, and $0.26\,{\rm m^{-1}}$, respectively, at the $256^3$ resolution. The corresponding values at $512^3$ resolution are approximately $0.10$, $0.11$, and $0.13\,{\rm m^{-1}}$. Based on the $256^3$ results, we estimate the physical diameters of oscillons to be approximately $5$--$8\,{\rm m^{-1}}$. We observe signatures of oscillon decay or destabilization beginning at $t\simeq215\,{\rm m^{-1}}$ and show three-dimensional contours through $t\simeq300\,{\rm m^{-1}}$, at which time these estimated diameters span approximately $20$--$30$ lattice points at $256^3$ resolution and $40$--$60$ points at $512^3$ resolution. The absence of a comparable decline in $f_{\rm osc}$ in the uncoupled case, in combination with a similar qualitative evolution of the three-dimensional density contours and physical diameters of oscillons remaining substantially larger than the physical lattice spacing, suggests that the observed decay or destabilization is physical and is unlikely to be due to insufficient resolution.

Our results suggest that kinetic interactions can induce decay and modify the evolution of otherwise stable, long-lived oscillons. Our main evidence is the decline in $f_{\rm osc}$ after $t\simeq220\,{\rm m^{-1}}$ which is absent in the uncoupled case. Nevertheless, we find no signatures indicating that oscillons decay into $\chi$. The kinetic interaction may instead destabilize the oscillons and redistribute their energy back into the $\phi$ sector. Distinguishing between these channels will require additional analysis. In future work, we will track oscillon field amplitudes, energy density profiles, physical diameters of the structures, and enclosed energies of individual inflaton configurations, as well as the $\chi$ energy density surrounding them. These additional tests may help characterize oscillon decay or destabilization and determine whether oscillon energy is transferred to the inflaton sector, to $\chi$, or both.

\section*{Acknowledgments}

We are thankful to the University of Virginia Research Computing group for access to the Rivanna and Afton high-performance computing clusters, where the $256^3$ lattice simulations presented in this work were performed. I.K. is also grateful to all members of the Department of Physics, particularly the Cosmology and Computing group at Kenyon College for their hospitality during his visit in summer 2025, when the initial and much of the work presented here were carried out. 

I.K. was supported by the WISE (Wise Investment in Scholarship Enhancement) Grant Program at the University of Virginia’s College at Wise. J.T.G. is supported by the National Science Foundation, PHY-2609652, awarded to Kenyon College.  Simulations for this work were carried out on hardware purchased through this award, and previous support from the National Science Foundation and Kenyon College.

\bibliography{main.bib}

@article{Cyncynates:2022wlq,
    author = "Cyncynates, David and Simon, Olivier and Thompson, Jedidiah O. and Weiner, Zachary J.",
    title = "{Nonperturbative structure in coupled axion sectors and implications for direct detection}",
    eprint = "2208.05501",
    archivePrefix = "arXiv",
    primaryClass = "hep-ph",
    doi = "10.1103/PhysRevD.106.083503",
    journal = "Phys. Rev. D",
    volume = "106",
    number = "8",
    pages = "083503",
    year = "2022"
}

@article{Cyncynates:2021rtf,
    author = "Cyncynates, David and Giurgica-Tiron, Tudor",
    title = "{Structure of the oscillon: The dynamics of attractive self-interaction}",
    eprint = "2104.02069",
    archivePrefix = "arXiv",
    primaryClass = "hep-ph",
    doi = "10.1103/PhysRevD.103.116011",
    journal = "Phys. Rev. D",
    volume = "103",
    number = "11",
    pages = "116011",
    year = "2021"
}

@article{Gardner:2026foj,
    author = "Gardner, J'sun and Giblin, John T. and Khan, Islam and Krosniak, Peter",
    title = "{On the Stability of Oscillons in the Presence of Direct Couplings}",
    journal = "",
    eprint = "2612.15438",
    archivePrefix = "arXiv",
    primaryClass = "astro-ph.CO",
    month = "12",
    year = "2026"
}

@article{Antusch:2015ziz,
    author = "Antusch, Stefan and Orani, Stefano",
    title = "{Impact of other scalar fields on oscillons after hilltop inflation}",
    eprint = "1511.02336",
    archivePrefix = "arXiv",
    primaryClass = "hep-ph",
    doi = "10.1088/1475-7516/2016/03/026",
    journal = "JCAP",
    volume = "03",
    pages = "026",
    year = "2016"
}

@article{Fodor:2009kf,
    author = "Fodor, Gyula and Forgacs, Peter and Horvath, Zalan and Mezei, Mark",
    title = "{Radiation of scalar oscillons in 2 and 3 dimensions}",
    eprint = "0903.0953",
    archivePrefix = "arXiv",
    primaryClass = "hep-th",
    doi = "10.1016/j.physletb.2009.03.054",
    journal = "Phys. Lett. B",
    volume = "674",
    pages = "319--324",
    year = "2009"
}

@article{Hertzberg:2010yz,
    author = "Hertzberg, Mark P.",
    title = "{Quantum Radiation of Oscillons}",
    eprint = "1003.3459",
    archivePrefix = "arXiv",
    primaryClass = "hep-th",
    reportNumber = "MIT-CTP-4130",
    doi = "10.1103/PhysRevD.82.045022",
    journal = "Phys. Rev. D",
    volume = "82",
    pages = "045022",
    year = "2010"
}

@article{Lozanov:2016hid,
    author = "Lozanov, Kaloian D. and Amin, Mustafa A.",
    title = "{Equation of State and Duration to Radiation Domination after Inflation}",
    eprint = "1608.01213",
    archivePrefix = "arXiv",
    primaryClass = "astro-ph.CO",
    doi = "10.1103/PhysRevLett.119.061301",
    journal = "Phys. Rev. Lett.",
    volume = "119",
    number = "6",
    pages = "061301",
    year = "2017"
}

@article{Planck:2018jri,
    author = "Akrami, Y. and others",
    collaboration = "Planck",
    title = "{Planck 2018 results. X. Constraints on inflation}",
    eprint = "1807.06211",
    archivePrefix = "arXiv",
    primaryClass = "astro-ph.CO",
    doi = "10.1051/0004-6361/201833887",
    journal = "Astron. Astrophys.",
    volume = "641",
    pages = "A10",
    year = "2020"
}

@article{vanDissel:2023zva,
    author = "van Dissel, Fabio and Pujolas, Oriol and Sfakianakis, Evangelos I.",
    title = "{Oscillon spectroscopy}",
    eprint = "2303.16072",
    archivePrefix = "arXiv",
    primaryClass = "hep-th",
    doi = "10.1007/JHEP07(2023)194",
    journal = "JHEP",
    volume = "07",
    pages = "194",
    year = "2023",
    note = "[Erratum: JHEP 04, 191 (2025)]"
}

@article{Ibe:2019vyo,
    author = "Ibe, Masahiro and Kawasaki, Masahiro and Nakano, Wakutaka and Sonomoto, Eisuke",
    title = "{Decay of I-ball/Oscillon in Classical Field Theory}",
    eprint = "1901.06130",
    archivePrefix = "arXiv",
    primaryClass = "hep-ph",
    reportNumber = "IPMU19-0002",
    doi = "10.1007/JHEP04(2019)030",
    journal = "JHEP",
    volume = "04",
    pages = "030",
    year = "2019"
}

@article{Antusch:2019qrr,
    author = "Antusch, Stefan and Cefal{\`a}, Francesco and Torrent{\'\i}, Francisco",
    title = "{Properties of Oscillons in Hilltop Potentials: energies, shapes, and lifetimes}",
    eprint = "1907.00611",
    archivePrefix = "arXiv",
    primaryClass = "hep-ph",
    doi = "10.1088/1475-7516/2019/10/002",
    journal = "JCAP",
    volume = "10",
    pages = "002",
    year = "2019"
}

@article{Gleiser:2019rvw,
    author = "Gleiser, Marcelo and Krackow, Max",
    title = "{Resonant configurations in scalar field theories: Can some oscillons live forever?}",
    eprint = "1906.04070",
    archivePrefix = "arXiv",
    primaryClass = "hep-th",
    doi = "10.1103/PhysRevD.100.116005",
    journal = "Phys. Rev. D",
    volume = "100",
    number = "11",
    pages = "116005",
    year = "2019"
}

@article{Salmi:2012ta,
    author = "Salmi, Petja and Hindmarsh, Mark",
    title = "{Radiation and Relaxation of Oscillons}",
    eprint = "1201.1934",
    archivePrefix = "arXiv",
    primaryClass = "hep-th",
    doi = "10.1103/PhysRevD.85.085033",
    journal = "Phys. Rev. D",
    volume = "85",
    pages = "085033",
    year = "2012"
}

@article{Kasuya:2002zs,
    author = "Kasuya, S. and Kawasaki, M. and Takahashi, Fuminobu",
    title = "{I-balls}",
    eprint = "hep-ph/0209358",
    archivePrefix = "arXiv",
    doi = "10.1016/S0370-2693(03)00344-7",
    journal = "Phys. Lett. B",
    volume = "559",
    pages = "99--106",
    year = "2003"
}

@article{Gleiser:1993pt,
    author = "Gleiser, Marcelo",
    title = "{Pseudostable bubbles}",
    eprint = "hep-ph/9308279",
    archivePrefix = "arXiv",
    reportNumber = "DART-HEP-93-05",
    doi = "10.1103/PhysRevD.49.2978",
    journal = "Phys. Rev. D",
    volume = "49",
    pages = "2978--2981",
    year = "1994"
}

@article{Bogolyubsky:1976sc,
    author = "Bogolyubsky, I. L. and Makhankov, V. G.",
    title = "{Dynamics of Heavy Spherically-Symmetric Pulsons}",
    reportNumber = "JINR-E2-10223",
    journal = "Pisma Zh. Eksp. Teor. Fiz.",
    volume = "25",
    pages = "120--123",
    year = "1977"
}

@article{Bogolyubsky:1976nx,
    author = "Bogolyubsky, I. L. and Makhankov, V. G.",
    title = "{On the Pulsed Soliton Lifetime in Two Classical Relativistic Theory Models}",
    reportNumber = "JINR-E2-9695",
    journal = "JETP Lett.",
    volume = "24",
    pages = "12",
    year = "1976"
}

@article{Zhang:2020bec,
    author = "Zhang, Hong-Yi and Amin, Mustafa A. and Copeland, Edmund J. and Saffin, Paul M. and Lozanov, Kaloian D.",
    title = "{Classical Decay Rates of Oscillons}",
    eprint = "2004.01202",
    archivePrefix = "arXiv",
    primaryClass = "hep-th",
    doi = "10.1088/1475-7516/2020/07/055",
    journal = "JCAP",
    volume = "07",
    pages = "055",
    year = "2020"
}

@article{Kallosh:2022vha,
    author = "Kallosh, Renata and Linde, Andrei",
    title = "{Dilaton-axion inflation with PBHs and GWs}",
    eprint = "2203.10437",
    archivePrefix = "arXiv",
    primaryClass = "hep-th",
    doi = "10.1088/1475-7516/2022/08/037",
    journal = "JCAP",
    volume = "08",
    number = "08",
    pages = "037",
    year = "2022"
}

@article{Linde:2018hmx,
    author = "Linde, Andrei and Wang, Dong-Gang and Welling, Yvette and Yamada, Yusuke and Ach{\'u}carro, Ana",
    title = "{Hypernatural inflation}",
    eprint = "1803.09911",
    archivePrefix = "arXiv",
    primaryClass = "hep-th",
    doi = "10.1088/1475-7516/2018/07/035",
    journal = "JCAP",
    volume = "07",
    pages = "035",
    year = "2018"
}

@article{Achucarro:2017ing,
    author = "Ach{\'u}carro, Ana and Kallosh, Renata and Linde, Andrei and Wang, Dong-Gang and Welling, Yvette",
    title = "{Universality of multi-field $\alpha$-attractors}",
    eprint = "1711.09478",
    archivePrefix = "arXiv",
    primaryClass = "hep-th",
    doi = "10.1088/1475-7516/2018/04/028",
    journal = "JCAP",
    volume = "04",
    pages = "028",
    year = "2018"
}

@misc{Li:2025xtf,
    author = "Li, Siyao",
    title = "{Oscillon Decay via Parametric Resonance: The Case of Three-Point Scalar Interactions}",
    eprint = "2511.03501",
    archivePrefix = "arXiv",
    primaryClass = "hep-ph",
    note = {},
    year = "2025"
}

@article{Li:2025ioq,
    author = "Li, Siyao and Yamaguchi, Masahide and Zhang, Ying-li",
    title = "{Decay and lifetime of oscillons coupled to an external scalar field: insights from instability band analysis}",
    eprint = "2507.13276",
    archivePrefix = "arXiv",
    primaryClass = "hep-ph",
    doi = "10.1088/1475-7516/2025/12/028",
    journal = "JCAP",
    volume = "12",
    pages = "028",
    year = "2025"
}

@article{Shafi:2024jig,
    author = "Shafi, Mohammed and Copeland, Edmund J. and Mahbub, Rafid and Mishra, Swagat S. and Basak, Soumen",
    title = "{Formation and decay of oscillons after inflation in the presence of an external coupling. Part I. Lattice simulations}",
    eprint = "2406.00108",
    archivePrefix = "arXiv",
    primaryClass = "hep-ph",
    doi = "10.1088/1475-7516/2024/10/082",
    journal = "JCAP",
    volume = "10",
    pages = "082",
    year = "2024"
}

@article{Copeland:1995fq,
    author = "Copeland, Edmund J. and Gleiser, M. and Muller, H. -R.",
    title = "{Oscillons: Resonant configurations during bubble collapse}",
    eprint = "hep-ph/9503217",
    archivePrefix = "arXiv",
    reportNumber = "SUSX-TH-95-3-3, FERMILAB-PUB-95-021-A, DART-HEP-95-01",
    doi = "10.1103/PhysRevD.52.1920",
    journal = "Phys. Rev. D",
    volume = "52",
    pages = "1920--1933",
    year = "1995"
}

@article{Felder:2000hj,
    author = "Felder, Gary N. and Garcia-Bellido, Juan and Greene, Patrick B. and Kofman, Lev and Linde, Andrei D. and Tkachev, Igor",
    title = "{Dynamics of symmetry breaking and tachyonic preheating}",
    eprint = "hep-ph/0012142",
    archivePrefix = "arXiv",
    reportNumber = "CITA-2000-60, SU-ITP-00-35, IFT-UAM-CSIC-00-40, FT-UAM-00-26, CERN-TH-2000-365",
    doi = "10.1103/PhysRevLett.87.011601",
    journal = "Phys. Rev. Lett.",
    volume = "87",
    pages = "011601",
    year = "2001"
}

@article{PhysRevD.64.123517,
  title = {Tachyonic instability and dynamics of spontaneous symmetry breaking},
  author = {Felder, Gary and Kofman, Lev and Linde, Andrei},
  journal = {Phys. Rev. D},
  volume = {64},
  issue = {12},
  pages = {123517},
  numpages = {19},
  year = {2001},
  month = {Nov},
  publisher = {American Physical Society},
  doi = {10.1103/PhysRevD.64.123517},
  url = {https://link.aps.org/doi/10.1103/PhysRevD.64.123517}
}

@ARTICLE{1982PhLB..116..329D,
       author = {{Dolgov}, A.~D. and {Linde}, A.~D.},
        title = "{Baryon asymmetry in the inflationary universe}",
      journal = {Physics Letters B},
         year = 1982,
        month = oct,
       volume = {116},
       number = {5},
        pages = {329-334},
          doi = {10.1016/0370-2693(82)90292-1},
       adsurl = {https://ui.adsabs.harvard.edu/abs/1982PhLB..116..329D}
}

@ARTICLE{1982PhLB..117...29A,
       author = {{Abbott}, L.~F. and {Farhi}, Edward and {Wise}, Mark B.},
        title = "{Particle production in the new inflationary cosmology}",
      journal = {Physics Letters B},
         year = 1982,
        month = nov,
       volume = {117},
       number = {1-2},
        pages = {29-33},
          doi = {10.1016/0370-2693(82)90867-X},
       adsurl = {https://ui.adsabs.harvard.edu/abs/1982PhLB..117...29A}
}

@article{Amin:2011hj,
    author = "Amin, Mustafa A. and Easther, Richard and Finkel, Hal and Flauger, Raphael and Hertzberg, Mark P.",
    title = "{Oscillons After Inflation}",
    eprint = "1106.3335",
    archivePrefix = "arXiv",
    primaryClass = "astro-ph.CO",
    doi = "10.1103/PhysRevLett.108.241302",
    journal = "Phys. Rev. Lett.",
    volume = "108",
    pages = "241302",
    year = "2012"
}

@article{Child:2013ria,
    author = "Child, Hillary L. and Giblin, Jr, John T. and Ribeiro, Raquel H. and Seery, David",
    title = "{Preheating with Non-Minimal Kinetic Terms}",
    eprint = "1305.0561",
    archivePrefix = "arXiv",
    primaryClass = "astro-ph.CO",
    doi = "10.1103/PhysRevLett.111.051301",
    journal = "Phys. Rev. Lett.",
    volume = "111",
    pages = "051301",
    year = "2013"
}

@article{Bhoonah:2020oov,
    author = "Bhoonah, Amit and Bramante, Joseph and Nerval, Simran and Song, Ningqiang",
    title = "{Gravitational Waves From Dark Sectors, Oscillating Inflatons, and Mass Boosted Dark Matter}",
    eprint = "2008.12306",
    archivePrefix = "arXiv",
    primaryClass = "hep-ph",
    doi = "10.1088/1475-7516/2021/04/043",
    journal = "JCAP",
    volume = "04",
    pages = "043",
    year = "2021"
}

@article{Mahbub:2023faw,
    author = "Mahbub, Rafid and Mishra, Swagat S.",
    title = "{Oscillon formation from preheating in asymmetric inflationary potentials}",
    eprint = "2303.07503",
    archivePrefix = "arXiv",
    primaryClass = "astro-ph.CO",
    doi = "10.1103/PhysRevD.108.063524",
    journal = "Phys. Rev. D",
    volume = "108",
    number = "6",
    pages = "063524",
    year = "2023"
}

@article{Aurrekoetxea:2023jwd,
    author = "Aurrekoetxea, Josu C. and Clough, Katy and Muia, Francesco",
    title = "{Oscillon formation during inflationary preheating with general relativity}",
    eprint = "2304.01673",
    archivePrefix = "arXiv",
    primaryClass = "gr-qc",
    doi = "10.1103/PhysRevD.108.023501",
    journal = "Phys. Rev. D",
    volume = "108",
    number = "2",
    pages = "023501",
    year = "2023"
}

@article{Adshead:2023nhk,
    author = "Adshead, Peter and Giblin, Jr., John T. and Pfaltzgraff-Carlson, Reid",
    title = "{Kinetic preheating after {\ensuremath{\alpha}}-attractor inflation}",
    eprint = "2311.17237",
    archivePrefix = "arXiv",
    primaryClass = "astro-ph.CO",
    doi = "10.1016/j.physletb.2024.138928",
    journal = "Phys. Lett. B",
    volume = "856",
    pages = "138928",
    year = "2024"
}

@article{Adshead:2024ykw,
    author = "Adshead, Peter and Giblin, Jr., John T. and Tishue, Avery",
    title = "{Gravitational waves from kinetic preheating}",
    eprint = "2402.16152",
    archivePrefix = "arXiv",
    primaryClass = "astro-ph.CO",
    doi = "10.1103/PhysRevD.110.043536",
    journal = "Phys. Rev. D",
    volume = "110",
    number = "4",
    pages = "043536",
    year = "2024"
}

@article{Krajewski:2022ezo,
    author = "Krajewski, Tomasz and Turzy{\'n}ski, Krzysztof",
    title = "{(P)reheating and gravitational waves in {\ensuremath{\alpha}}-attractor models}",
    eprint = "2204.12909",
    archivePrefix = "arXiv",
    primaryClass = "astro-ph.CO",
    doi = "10.1088/1475-7516/2022/10/005",
    journal = "JCAP",
    volume = "10",
    pages = "005",
    year = "2022"
}

@misc{Iarygina:2020dwe,
    author = "Iarygina, Oksana and Sfakianakis, Evangelos I. and Wang, Dong-Gang and Achucarro, Ana",
    title = "{Multi-field Inflation and Preheating in Asymmetric $\alpha$-Attractors}",
    eprint = "2005.00528",
    archivePrefix = "arXiv",
    primaryClass = "astro-ph.CO",
    note = {},
    year = "2020"
}

@article{Krajewski:2018moi,
    author = "Krajewski, Tomasz and Turzy{\'n}ski, Krzysztof and Wieczorek, Micha{\l}",
    title = "{On preheating in $\alpha$-attractor models of inflation}",
    eprint = "1801.01786",
    archivePrefix = "arXiv",
    primaryClass = "astro-ph.CO",
    doi = "10.1140/epjc/s10052-019-7155-z",
    journal = "Eur. Phys. J. C",
    volume = "79",
    number = "8",
    pages = "654",
    year = "2019"
}

@article{Iarygina_2019,
doi = {10.1088/1475-7516/2019/06/027},
url = {https://doi.org/10.1088/1475-7516/2019/06/027},
year = {2019},
month = {jun},
publisher = {},
volume = {2019},
number = {06},
pages = {027},
author = {Iarygina, Oksana and Sfakianakis, Evangelos I. and Wang, Dong-Gang and Achúcarro, Ana},
title = {Universality and scaling in multi-field $\alpha$-attractor preheating},
journal = {Journal of Cosmology and Astroparticle Physics}
}

@article{Kallosh:2013maa,
    author = "Kallosh, Renata and Linde, Andrei",
    title = "{Non-minimal Inflationary Attractors}",
    eprint = "1307.7938",
    archivePrefix = "arXiv",
    primaryClass = "hep-th",
    doi = "10.1088/1475-7516/2013/10/033",
    journal = "JCAP",
    volume = "10",
    pages = "033",
    year = "2013"
}

@article{Tegmark_2004,
   title={Cosmological parameters from {SDSS} and {WMAP}},
   volume={69},
   ISSN={1550-2368},
   url={https://doi.org/10.1103/PhysRevD.69.103501},
   DOI={10.1103/PhysRevD.69.103501},
   number={10},
   pages={103501},
   journal={Physical Review D},
   publisher={American Physical Society (APS)},
   author={Tegmark, Max and Strauss, Michael A. and Blanton, Michael R. and Abazajian, Kevork and Dodelson, Scott and Sandvik, Havard and Wang, Xiaomin and Weinberg, David H. and Zehavi, Idit and Bahcall, Neta A. and others},
   year={2004},
   month={May}
}

@article{Seljak_2005,
   title={Cosmological parameter analysis including {SDSS} {Ly$\alpha$} forest and galaxy bias: Constraints on the primordial spectrum of fluctuations, neutrino mass, and dark energy},
   volume={71},
   ISSN={1550-2368},
   url={https://doi.org/10.1103/PhysRevD.71.103515},
   DOI={10.1103/PhysRevD.71.103515},
   number={10},
   pages={103515},
   journal={Physical Review D},
   publisher={American Physical Society (APS)},
   author={Seljak, Uro{\v{s}} and Makarov, Alexey and McDonald, Patrick and Anderson, Scott F. and Bahcall, Neta A. and Brinkmann, J. and Burles, Scott and Cen, Renyue and Doi, Mamoru and Gunn, James E. and others},
   year={2005},
   month={May}
}

@article{blake_2011,
  title={The {WiggleZ} Dark Energy Survey: mapping the distance--redshift relation with baryon acoustic oscillations},
  author={Blake, Chris and Kazin, Eyal A and Beutler, Florian and Davis, Tamara M and Parkinson, David and Brough, Sarah and Colless, Matthew and Contreras, Carlos and Couch, Warrick and Croom, Scott and others},
  journal={Monthly Notices of the Royal Astronomical Society},
  volume={418},
  number={3},
  pages={1707--1724},
  year={2011},
  publisher={The Royal Astronomical Society}
}

@article{Traschen:1990sw,
    author = "Traschen, Jennie H. and Brandenberger, Robert H.",
    title = "{Particle Production During Out-of-equilibrium Phase Transitions}",
    reportNumber = "BROWN-HET-731",
    doi = "10.1103/PhysRevD.42.2491",
    journal = "Phys. Rev. D",
    volume = "42",
    pages = "2491--2504",
    year = "1990"
}

@article{Kofman_1994,
   title={Reheating after Inflation},
   volume={73},
   ISSN={0031-9007},
   url={http://dx.doi.org/10.1103/PhysRevLett.73.3195},
   DOI={10.1103/physrevlett.73.3195},
   number={24},
   journal={Physical Review Letters},
   publisher={American Physical Society (APS)},
   author={Kofman, Lev and Linde, Andrei and Starobinsky, Alexei A.},
   year={1994},
   month={Dec},
   pages={3195–3198}
}

@article{Shtanov_1995,
   title={Universe reheating after inflation},
   volume={51},
   ISSN={0556-2821},
   url={http://dx.doi.org/10.1103/PhysRevD.51.5438},
   DOI={10.1103/physrevd.51.5438},
   number={10},
   journal={Physical Review D},
   publisher={American Physical Society (APS)},
   author={Shtanov, Y. and Traschen, J. and Brandenberger, R.},
   year={1995},
   month={May},
   pages={5438–5455}
}

@article{Saffin:2006yk,
    author = "Saffin, Paul M. and Tranberg, Anders",
    title = "{Oscillons and quasi-breathers in D+1 dimensions}",
    eprint = "hep-th/0610191",
    archivePrefix = "arXiv",
    reportNumber = "DAMTP-2006-98",
    doi = "10.1088/1126-6708/2007/01/030",
    journal = "JHEP",
    volume = "01",
    pages = "030",
    year = "2007"
}

@article{Antusch_2018,
   title={Oscillons from string moduli},
   volume={2018},
   ISSN={1029-8479},
   url={http://dx.doi.org/10.1007/JHEP01(2018)083},
   DOI={10.1007/jhep01(2018)083},
   number={1},
   journal={Journal of High Energy Physics},
   publisher={Springer Science and Business Media LLC},
   author={Antusch, Stefan and Cefalà, Francesco and Krippendorf, Sven and Muia, Francesco and Orani, Stefano and Quevedo, Fernando},
   year={2018},
   month={Jan}
}

@article{Olle:2019kbo,
    author = "Oll\'e, Jan and Pujol\`as, Oriol and Rompineve, Fabrizio",
    title = "{Oscillons and Dark Matter}",
    eprint = "1906.06352",
    archivePrefix = "arXiv",
    primaryClass = "hep-ph",
    doi = "10.1088/1475-7516/2020/02/006",
    journal = "JCAP",
    volume = "02",
    pages = "006",
    year = "2020"
}

@article{Lozanov:2017hjm,
    author = "Lozanov, Kaloian D. and Amin, Mustafa A.",
    title = "{Self-resonance after inflation: oscillons, transients and radiation domination}",
    eprint = "1710.06851",
    archivePrefix = "arXiv",
    primaryClass = "astro-ph.CO",
    doi = "10.1103/PhysRevD.97.023533",
    journal = "Phys. Rev. D",
    volume = "97",
    number = "2",
    pages = "023533",
    year = "2018"
}

@article{Amin:2014eta,
    author = "Amin, Mustafa A. and Hertzberg, Mark P. and Kaiser, David I. and Karouby, Johanna",
    title = "{Nonperturbative Dynamics Of Reheating After Inflation: A Review}",
    eprint = "1410.3808",
    archivePrefix = "arXiv",
    primaryClass = "hep-ph",
    doi = "10.1142/S0218271815300037",
    journal = "Int. J. Mod. Phys. D",
    volume = "24",
    pages = "1530003",
    year = "2015"
}

@article{Amin:2010xe,
    author = "Amin, Mustafa A.",
    title = "{Inflaton fragmentation: Emergence of pseudo-stable inflaton lumps (oscillons) after inflation}",
    eprint = "1006.3075",
    archivePrefix = "arXiv",
    primaryClass = "astro-ph.CO",
    month = "6",
    year = "2010",
    journal = {arXiv e-prints},
}

@article{Kallosh:2013yoa,
    author = "Kallosh, Renata and Linde, Andrei and Roest, Diederik",
    title = "{Superconformal Inflationary $\alpha$-Attractors}",
    eprint = "1311.0472",
    archivePrefix = "arXiv",
    primaryClass = "hep-th",
    doi = "10.1007/JHEP11(2013)198",
    journal = "JHEP",
    volume = "11",
    pages = "198",
    year = "2013"
}

@article{Kallosh:2014rga,
    author = "Kallosh, Renata and Linde, Andrei and Roest, Diederik",
    title = "{Large field inflation and double $\alpha$-attractors}",
    eprint = "1405.3646",
    archivePrefix = "arXiv",
    primaryClass = "hep-th",
    doi = "10.1007/JHEP08(2014)052",
    journal = "JHEP",
    volume = "08",
    pages = "052",
    year = "2014"
}

@article{PhysRevD.23.347,
  title = {Inflationary universe: A possible solution to the horizon and flatness problems},
  author = {Guth, Alan H.},
  journal = {Phys. Rev. D},
  volume = {23},
  issue = {2},
  pages = {347--356},
  numpages = {0},
  year = {1981},
  month = {Jan},
  publisher = {American Physical Society},
  doi = {10.1103/PhysRevD.23.347},
  url = {https://link.aps.org/doi/10.1103/PhysRevD.23.347}
}

@article{Kofman:1997yn,
    author = "Kofman, Lev and Linde, Andrei D. and Starobinsky, Alexei A.",
    title = "{Towards the theory of reheating after inflation}",
    eprint = "hep-ph/9704452",
    archivePrefix = "arXiv",
    reportNumber = "IFA-97-28, SU-ITP-97-18",
    doi = "10.1103/PhysRevD.56.3258",
    journal = "Phys. Rev. D",
    volume = "56",
    pages = "3258--3295",
    year = "1997"
}

@article{Linde:1981mu,
    author = "Linde, Andrei D.",
    editor = "Fang, Li-Zhi and Ruffini, R.",
    title = "{A New Inflationary Universe Scenario: A Possible Solution of the Horizon, Flatness, Homogeneity, Isotropy and Primordial Monopole Problems}",
    reportNumber = "LEBEDEV-81-229",
    doi = "10.1016/0370-2693(82)91219-9",
    journal = "Phys. Lett. B",
    volume = "108",
    pages = "389--393",
    year = "1982"
}

@article{Linde:1982zj,
    author = "Linde, Andrei D.",
    title = "{Coleman-Weinberg Theory and a New Inflationary Universe Scenario}",
    reportNumber = "LEBEDEV-82-88",
    doi = "10.1016/0370-2693(82)90086-7",
    journal = "Phys. Lett. B",
    volume = "114",
    pages = "431--435",
    year = "1982"
}

@article{Albrecht:1982wi,
    author = "Albrecht, Andreas and Steinhardt, Paul J.",
    editor = "Fang, Li-Zhi and Ruffini, R.",
    title = "{Cosmology for Grand Unified Theories with Radiatively Induced Symmetry Breaking}",
    reportNumber = "UPR-0185T",
    doi = "10.1103/PhysRevLett.48.1220",
    journal = "Phys. Rev. Lett.",
    volume = "48",
    pages = "1220--1223",
    year = "1982"
}

@article{Linde:1983gd,
    author = "Linde, Andrei D.",
    title = "{Chaotic Inflation}",
    doi = "10.1016/0370-2693(83)90837-7",
    journal = "Phys. Lett. B",
    volume = "129",
    pages = "177--181",
    year = "1983"
}

@article{PhysRevLett.48.1437,
  title = {Reheating an Inflationary Universe},
  author = {Albrecht, Andreas and Steinhardt, Paul J. and Turner, Michael S. and Wilczek, Frank},
  journal = {Phys. Rev. Lett.},
  volume = {48},
  issue = {20},
  pages = {1437--1440},
  numpages = {0},
  year = {1982},
  month = {May},
  publisher = {American Physical Society},
  doi = {10.1103/PhysRevLett.48.1437},
  url = {https://link.aps.org/doi/10.1103/PhysRevLett.48.1437}
}

\end{document}